\documentclass[letterpaper,twocolumn,10pt]{article}
\usepackage{usenix2019_v3_squeeze}

\usepackage{epsfig,endnotes}
\usepackage[scaled=0.75]{beramono}
\usepackage{amsmath,amsthm}
\usepackage[ruled, noend, vlined]{algorithm2e}
\usepackage{listings}
\usepackage{colortbl}
\usepackage{balance}
\usepackage{graphicx}
\usepackage{enumitem}
\usepackage{siunitx}
\usepackage{pifont}
\usepackage{tikz}
\usetikzlibrary{tikzmark,calc}
\ifx\noeditingmarks\undefined
  \usepackage[textsize=tiny,textwidth=0.6in]{todonotes}
\else
  \usepackage[disable]{todonotes}
\fi

\usepackage{booktabs}
\usepackage{tabularx}
\usepackage{multirow}
\usepackage{array}
\usepackage[textfont={it}, font={small,bf}]{caption}
\usepackage{subcaption}
\usepackage{xspace}

\DeclareRobustCommand{\ph}[1]{\textbf{#1}}

\newcommand{\sys}{\textsc{Chigusa}\xspace}

\newcommand{\cnum}[1]{{\ding{\numexpr181+#1\relax}}}

\definecolor{lstkw}{RGB}{0,0,170}
\definecolor{lstcom}{RGB}{0,120,0}
\definecolor{lststr}{RGB}{163,21,21}
\definecolor{lstapi}{RGB}{130,0,130}
\definecolor{lstnum}{RGB}{120,120,120}
\lstdefinestyle{cstyle}{
  language=C++,
  basicstyle=\ttfamily\footnotesize,
  keywordstyle=\color{lstkw}\bfseries,
  commentstyle=\color{lstcom}\itshape,
  stringstyle=\color{lststr},
  emphstyle=\color{lstapi}\bfseries,
  numberstyle=\tiny\color{lstnum},
  showstringspaces=false,
  columns=fullflexible, keepspaces=true,
}
\newcommand{\lstsec}[1]{{\color{lstcom}\itshape\S\ref*{#1}}}

\begin{document}
\hypersetup{ colorlinks=true, linkcolor=purple, citecolor=blue,
  urlcolor=magenta, }

\title{\sys: Efficient Multiprogramming for Local Generative AI Applications \\ with Cooperative Runtimes}

\author{ {\rm Kaiwen Xue}\\
  University of Michigan\\
  kaiwenx@umich.edu \and {\rm Xunjie Wang}\\
  Shanghai Jiao Tong University\\
  vectorxj@sjtu.edu.cn \\
  \and {\rm Shiqi He}\\
  University of Michigan\\
  shiqihe@umich.edu \\
  \and {\rm Rishika Varma Kalidindi}\\
  University of Texas at Austin\\
  rishikavarma@utexas.edu \\
  \and {\rm Nishil Talati}\\
  University of Michigan\\
  University of Illinois Urbana-Champaign\\
  nishil@illinois.edu \\
  \and {\rm Mosharaf Chowdhury}\\
  University of Michigan\\
  mosharaf@umich.edu \and {\rm Peng Huang}\\
  University of Michigan\\
  ryanph@umich.edu
}

\maketitle
\pagestyle{plain}

\begin{abstract}

Users increasingly run generative AI (GenAI) inference on personal devices for
cost, latency, and privacy reasons. As with traditional multiprogramming, they
also want to run multiple GenAI applications concurrently. Together, they easily
exceed GPU compute and memory capacity. Existing approaches fall into two
extremes. Inference runtimes can adapt to limited GPU memory through model-aware
offloading, but each operates in isolation. GPU-sharing systems coordinate
applications without knowing runtime semantics, leading to inefficient memory
oversubscription while keeping execution confined to the GPU.

We present \sys, a system for multiprogramming on-device GenAI applications
through cooperative runtimes. Our key insight is that runtimes' model-aware
offloading, which we unify as \textit{device execution strategies}, lets an
application keep running effectively across varying GPU memory budgets, making
its demand elastic enough to be reshaped dynamically for cross-application
scheduling. \sys coordinates heterogeneous runtimes through a narrow interface
that exposes runtime semantics, enabling fine-grained strategy reconfiguration
and informed resource control. Separating mechanism from policy, it also lets
users define custom scheduling policies. Evaluation results on three popular
runtimes show that \sys simultaneously reduces interactive latency by
1.7$\times$ and improves background throughput by 1.45$\times$ on average over
the best transparent GPU sharing solution.

\end{abstract}

\section{Introduction}
\label{sec:intro}

Generative AI now powers many features across productivity, coding, and creative
software. Increasingly, these applications run inference on-device for cost,
latency, privacy, and offline
availability~\cite{freetoken-arxiv,ondevice-lm-survey, foundry-local}. One
typical device is a desktop or workstation with a consumer GPU, a multi-core
CPU, and host DRAM~\cite{nvidia-rtx-ces2026}. As with traditional
multiprogramming, users run several of these applications at once. For instance,
a developer on an NVIDIA RTX workstation may run Handy for
dictation~\cite{handy}, an IDE's chat feature for code
questions~\cite{vscode-local-models}, OpenCode as a background coding
agent~\cite{opencode}, and ComfyUI for UI mockups~\cite{comfyUI}, all on local
models.

\begin{figure}[t]
  \centering
  \captionsetup[subfigure]{font=footnotesize}
  \begin{subfigure}{0.322\columnwidth}
    \centering
    \includegraphics[width=\linewidth]{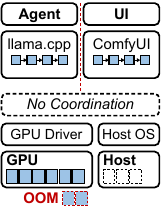}
    \caption{Isolated Runtimes}
    \label{fig:intro-isolated}
  \end{subfigure}\hfill\vrule\hfill
  \begin{subfigure}{0.322\columnwidth}
    \centering
    \includegraphics[width=\linewidth]{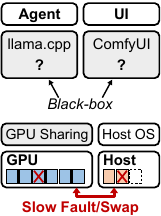}
    \caption{Black-box Sharing}
    \label{fig:intro-blackbox}
  \end{subfigure}\hfill\vrule\hfill
  \begin{subfigure}{0.322\columnwidth}
    \centering
    \includegraphics[width=\linewidth]{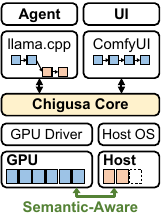}
    \caption{\sys}
    \label{fig:intro-ours}
  \end{subfigure}
  \vspace{-0.1in}
  \caption{A coding agent on llama.cpp and a UI mockup generator on ComfyUI
      share one GPU. (a) Isolated runtimes each keep their model on the GPU and
      run out of memory. (b) Black-box GPU sharing cannot see inside the
      runtimes, so it relies on slow page faults (red crosses) and swaps. (c)
      \sys coordinates the runtimes' execution strategies with their semantics,
      running part of the agent's model on the CPU.}
  \label{fig:intro}
\end{figure}

Each application has its own performance objective: \emph{low latency} for
dictation, \emph{reading-speed generation} for chat, and \emph{high throughput}
for the coding agent and image generator. Meeting them concurrently is
challenging. First, capable models are resource-heavy. A single request needs
substantial GPU compute and up to tens of gigabytes of memory for weights and
request state. Since users pick the most capable model that fits and vendors
size releases to a single GPU~\cite{muse-glimmer-arxiv}, several applications
easily oversubscribe GPU memory and contend for GPU compute. Second, demand is
bursty. Unlike a text editor (always low) or a video game (steadily high), an AI
application's demand is both sporadic and heavy when active. Chat runs only
while answering and the coding agent only between tool calls, yet each request
abruptly requires a large share of GPU memory and compute. Holding those
resources while idle strands scarce GPU capacity, whereas releasing them stalls
the next request with slow weight reloads.

Multiprogramming is a core OS responsibility, yet existing approaches fall into
two extremes: leaving applications to manage the GPU in isolation, or managing
it transparently beneath them. Since today's OS mostly manages the CPU and host
DRAM, most deployments take the first route, leaving the GPU to diverse,
model-specific \emph{inference
runtimes}~\cite{llama-cpp,ollama,vllm-sosp2023,sd-cpp,comfyUI,
ktransformers-sosp2025,powerinfer-sosp2024}. Each application runs inside an
isolated runtime that assumes exclusive GPU ownership
(Figure~\ref{fig:intro-isolated}). When concurrent models exceed GPU memory,
some runtimes \emph{offload} part of a model to host memory, but they fix the
split at startup~\cite{llama-cpp} or adjust it greedily to free
memory~\cite{freetoken-arxiv,comfy-aimdo,ollama,llama-cpp-fit}, blind to other
applications' performance requirements.

Conversely, GPU-level approaches coordinate applications by multiplexing the GPU
from outside, treating runtimes as black boxes
(Figure~\ref{fig:intro-blackbox}). Compute-sharing
systems~\cite{mps,reef-osdi2022,orion-eurosys2024,lithos-sosp2025,
xsched-osdi2025} assume all models fit in GPU memory. When they do not, demand
paging~\cite{cuda-uvm,tgs-nsdi2023} thrashes, as each inference step reads all
model weights. Model swapping~\cite{llama-swap,vllm-sleeping,
llama-cpp-model-switch,nixie-osdi2026} time-shares the GPU, yet each switch,
however optimized, must reload evicted models over PCIe, stalling background
jobs and delaying bursty interactive requests. Moreover, because they keep all
computation on the GPU, an oversubscribed GPU caps their performance while the
host CPU sits idle.

These two approaches leave a fundamental gap: an inference runtime can control
how its model uses GPU and host resources but lacks cross-application
coordination, whereas a transparent manager can coordinate but lacks the
knowledge and control of each runtime's execution. Efficient multiprogramming
requires \emph{both} global coordination and fine-grained control over each
runtime's hardware resources. However, simply consolidating all applications
onto one OS model
service~\cite{apple-foundation-models,windows-ai,android-aicore,llms-arxiv,
elms-mobicom2025} or vendor stack~\cite{qualcomm-sdk,nvidia-nim-rtx} would
require rewriting applications and give up the open-source runtimes that first
support new models and quantizations.

We present \textbf{\sys}, a multi-resource coordination system for concurrent
on-device AI applications. Inspired by paravirtualization~\cite{xen-sosp2003},
\sys gets the best of both worlds with modest runtime changes and a narrow
interface that exposes semantics and adapts execution dynamically
(Figure~\ref{fig:intro-ours}).

\ph{Insight.} Existing runtime offloading mechanisms, unified as \textit{device
execution strategies}, make each runtime's resource demand \emph{elastic}.
Partial offloading~\cite{powerinfer-sosp2024,kairox-osdi2026,hetegen-mlsys2024}
splits a model's weights into self-contained pieces, such as transformer
layers~\cite{llama-cpp,flexgen-icml2023,deepspeed-inference-sc2022}, MoE
experts~\cite{ktransformers-sosp2025,fiddler-iclr2025,moe-lightning-asplos2025,
hybrimoe-dac2025,moe-infinity-arxiv,moe-offloading-arxiv,freetoken-arxiv,
local-moe-slo-osdi2026}, or diffusion
blocks~\cite{comfyUI,comfy-aimdo,sd-cpp,diffusers-offload}. A runtime's device
execution strategy decides whether each piece stays on the GPU or lives in host
memory and runs on the CPU. Offloading frees GPU memory and compute at the cost
of host DRAM, CPU compute, and PCIe bandwidth. A runtime thus keeps running more
slowly with less GPU memory instead of stalling. For example, when the user asks
ComfyUI for a UI mockup, \sys moves some layers of the background coding agent's
llama.cpp to the CPU (Figure~\ref{fig:intro-ours}), so ComfyUI keeps its
whole model to finish faster on the GPU while the agent keeps progressing.

\ph{Challenges.} Exploiting this elasticity requires reconfiguring strategies
\emph{continuously and quickly}, as demand shifts across requests and across
phases within a request, such as compute-bound prefill and bandwidth-bound
decode. This raises three challenges. First, different inference runtimes
offload memory in distinct ways, so \sys must coordinate resources without
runtime-specific model logic. Second, because requests can last minutes,
strategies must switch mid-request, yet runtimes cannot change placement while
GPU work is in flight. Safe reconfiguration requires knowing when each runtime
can switch and distinguishing read-only weights from mutable KV state. Third,
concurrent partial offloading shares GPU, CPU, and PCIe, so memory budgets alone
cannot stop background steps or transfers from delaying interactive work.
Diverse objectives also preclude a single fixed policy.

\sys separates policy from mechanism. Applications declare only intrinsic goals
(a deadline or best-effort throughput), and a user-defined policy decides
cross-application trade-offs such as priorities and throughput shares. The \sys
\emph{core} provides the mechanism every policy shares: safe strategy
reconfiguration and policy enforcement.

To address the first two challenges (\S\ref{sec:design}), each runtime links an
in-process \sys driver that exposes runtime semantics to the central \sys core
(\S\ref{sec:overview}, Figure~\ref{fig:overview}). Like a paravirtualized guest
making hypercalls, the runtime reports \emph{step boundaries} between GPU
launches where placement can change (e.g., an LLM batch's CUDA graph or several
diffusion blocks) and declares memory as opaque read-only or mutable regions,
while running offloaded computation on the CPU or streaming offloaded weights to
the GPU. The core then schedules memory transfers, which the driver copies in
the background during a step, and applies new placements region by region at
step boundaries, without overcommitting GPU memory.

To address the third challenge, \sys supports custom policies via a single
\texttt{schedule} callback (\S\ref{sec:scheduling}). On scheduling events, the
callback uses global application status from the core to return a plan that
selects each strategy and decides whether the next step runs now, waits for its
new placement, or pauses so background steps do not contend with
latency-critical ones for GPU compute or PCIe. Static partitioning, Nixie-style
model swapping~\cite{nixie-osdi2026}, and SLO-aware policies are each a short
function on this interface.

We implement \sys in three popular GenAI inference runtimes. This paper makes
the following contributions:
\begin{itemize}[nosep,leftmargin=*]
  \item We observe that inference runtimes' device execution strategies let
  runtimes trade GPU memory for other hardware resources more efficiently than
  black-box methods, enabling concurrent applications to share an oversubscribed
  GPU better.
  \item We design a narrow cooperative interface around memory regions and step
  boundaries that lets a central core quickly and safely reconfigure strategies
  at a fine granularity.
  \item We separate policy from mechanism via a simple \texttt{schedule}
  callback that controls memory budgets and step admission, allowing users to
  develop various multi-resource scheduling policies tailored to their needs.
  \item We evaluate \sys across four workloads on two GPUs, simultaneously
  reducing interactive latency by 1.7$\times$ and improving background
  throughput by 1.45$\times$ on average over the best transparent solution.
\end{itemize}

\section{Background \& Motivation}
\label{sec:motivation}

\subsection{On-Device AI Workloads}
\label{sec:motiv-background}

Personal devices often pair one discrete GPU with a multi-core CPU and host
DRAM~\cite{freetoken-arxiv}, and as with traditional multiprogramming, users run
multiple GenAI applications concurrently. Applications differ in their
objectives: dictation must return the transcript shortly after the user stops
speaking, IDE chat needs sub-second TTFT and reading-speed TPOT, and background
coding agents and image generators want throughput. Because on-device models are
sized for a single GPU~\cite{muse-glimmer-arxiv}, running several together
easily oversubscribes GPU memory and compute.

Demand also shifts on two time scales. Across requests, it is bursty: chat idles
during user think time and agents pause for tool calls. Within a request, it
changes by phase: compute-bound prefill versus bandwidth-bound decode in an LLM,
and text encoder, denoiser, and VAE in a diffusion pipeline.

These properties make existing GPU multiplexing solutions ineffective or
inefficient. GPU compute-sharing
systems~\cite{mps,reef-osdi2022,orion-eurosys2024,lithos-sosp2025,xsched-osdi2025}
assume that all active models fit in GPU memory. Demand
paging~\cite{cuda-uvm,tgs-nsdi2023} thrashes because every step transfers all
model weights required for computation. Model
swapping~\cite{llama-swap,vllm-sleeping,llama-cpp-model-switch} evicts whole
models to the host and reloads them when active. Even with proactive migration
like that in Nixie~\cite{nixie-osdi2026}, frequent swaps remain costly as
applications become busier.

\subsection{Elasticity of Inference Runtimes}
\label{sec:motiv-strategies}

\begin{figure}[t]
  \centering
  \includegraphics[width=\columnwidth]{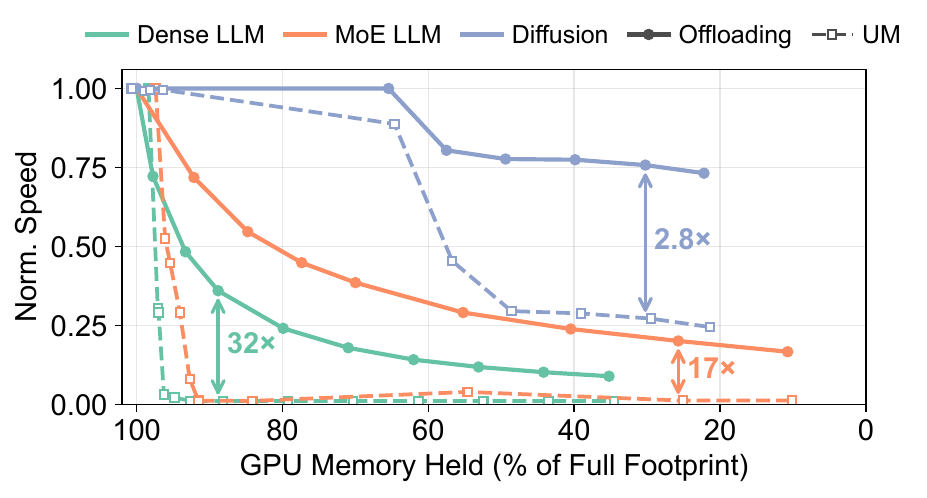}
  \caption{Speed of layer pipelining (dense LLM decode), expert pipelining (MoE
  LLM decode), and weight streaming (diffusion) versus unified memory (UM) as
  GPU memory budget shrinks.}
  \label{fig:motiv-operating-range}
\end{figure}

\ph{Background: partial offloading.}
Instead of moving whole models or pages, a system can change how much of each
model stays on the GPU. Modern inference runtimes already do this, but only to
run a single model larger than GPU memory, not to share the GPU across
applications. A runtime may offload layers or diffusion
blocks~\cite{llama-cpp,comfyUI}, MoE
experts~\cite{ktransformers-sosp2025,fiddler-iclr2025,hybrimoe-dac2025,moe-infinity-arxiv},
cold neurons~\cite{powerinfer-sosp2024}, tensor slices~\cite{hetegen-mlsys2024},
or part of the KV cache~\cite{neo-mlsys2025}, and either compute them on the CPU
or copy them over PCIe to the
GPU~\cite{flexgen-icml2023,moe-lightning-asplos2025}.

We refer to a runtime's choice as its \textit{device execution strategy}, which
determines where each model component resides and which processor computes it.
Popular inference runtimes have three common strategies. \textit{Layer
pipelining}~\cite{llama-cpp} runs some transformer layers on the CPU,
\textit{expert
pipelining}~\cite{llama-cpp,ktransformers-sosp2025,fiddler-iclr2025} runs
offloaded MoE experts on the CPU, and \textit{weight
streaming}~\cite{comfyUI,comfy-aimdo,flexgen-icml2023} copies offloaded weights
to the GPU in every pass.

\paragraph{Elastic resource demands.}
Device execution strategies decompose a model into self-contained scheduling
units, such as layers, experts, or blocks, that can run from host memory. Unlike
black-box paging, which stalls the step on page faults, the three common
offloading approaches uses runtime semantics and runs up to 32$\times$,
17$\times$, and 2.8$\times$ faster than UM at the same GPU memory
(Figure~\ref{fig:motiv-operating-range}). This trades GPU memory and compute for
host DRAM, CPU compute, or PCIe bandwidth, making a runtime's resource demand
elastic across all of them. Speed also degrades gradually, so one can shift a
few units at a time instead of evicting whole models. 

\subsection{Coordination Challenges}
\label{sec:motiv-challenges}

\begin{figure}[t]
  \centering
  \captionsetup[subfigure]{font=footnotesize,skip=1pt}
  \includegraphics[width=\columnwidth]{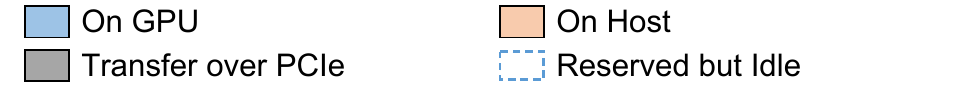}
  \begin{subfigure}{\columnwidth}
    \includegraphics[width=\linewidth]{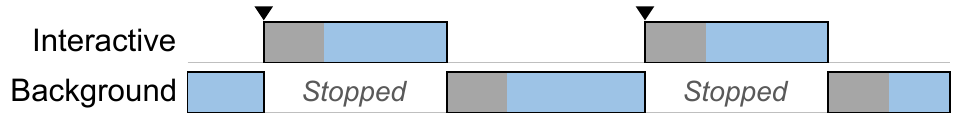}
    \caption{Model Swapping: full speed, but each swap stalls both apps}
    \label{fig:motiv-timeline-swap}
  \end{subfigure}
  \begin{subfigure}{\columnwidth}
    \includegraphics[width=\linewidth]{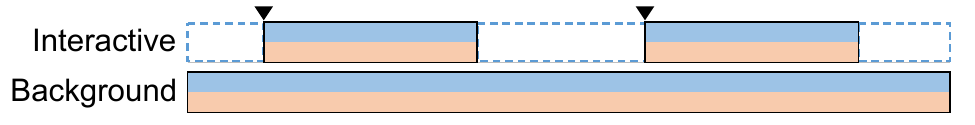}
    \caption{Static Split (Even): no swaps, but both apps are slower}
    \label{fig:motiv-timeline-even}
  \end{subfigure}
  \begin{subfigure}{\columnwidth}
    \includegraphics[width=\linewidth]{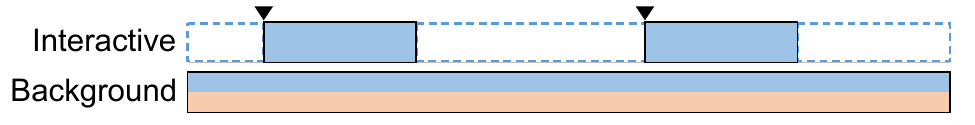}
    \caption{Static Split (Priority): no swaps, but idle memory is wasted}
    \label{fig:motiv-timeline-priority}
  \end{subfigure}
  \begin{subfigure}{\columnwidth}
    \includegraphics[width=\linewidth]{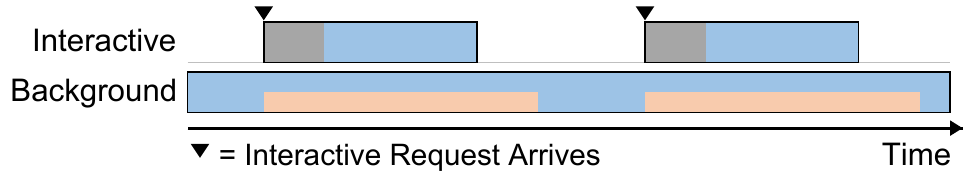}
    \caption{Dynamic Reconfiguration: reuses idle memory, background never stops}
    \label{fig:motiv-timeline-dynamic}
  \end{subfigure}
  \caption{Concurrent execution methods of two applications whose models together exceed GPU memory.}
  \label{fig:motiv-timeline}
\end{figure}

In Figure~\ref{fig:motiv-timeline}, model swapping
(\subref{fig:motiv-timeline-swap}) stalls on each switch and static splits
(\subref{fig:motiv-timeline-even}, \subref{fig:motiv-timeline-priority}) either
slow both apps or strand idle memory, whereas dynamic reconfiguration
(\subref{fig:motiv-timeline-dynamic}) reuses idle memory and keeps the
background app running offloaded. Dynamic reconfiguration raises three
challenges:

\paragraph{Runtime heterogeneity.}
No single device execution strategy fits all models. For example, LLM decoding
favors CPU offloading because PCIe transfers take longer than CPU compute, while
diffusion denoising favors weight streaming because the CPU is too slow. Each
runtime therefore implements its own strategies and chooses among them in
isolation, either at startup or within a fixed local budget. Some runtimes adapt
their offloading to available
memory~\cite{freetoken-arxiv,comfy-aimdo,ollama,llama-cpp-fit}, but greedily and
without coordinating with other applications. Transparent OS or driver
layers~\cite{cuda-uvm,nixie-osdi2026} see all applications but lack runtime
semantics. Runtimes must therefore cooperate with a central coordinator through
a common interface that exposes their semantics without the coordinator encoding
any model or application logic.

\paragraph{Reconfiguration granularity.}
Reconfiguring per request is too coarse, as GenAI requests often last tens of
seconds or minutes, so waiting for one to finish would miss sub-second
interactive requirements. Reconfiguring at arbitrary points mid-step is unsafe,
because switching an active decode pass from the GPU to the CPU with kernels in
flight requires intricate state synchronization. Inference requests run as
discrete \textit{steps}, such as a graph launch per LLM batch or a few denoising
blocks, each lasting milliseconds to under a second with no GPU work in flight
between them. Step boundaries are thus the natural granularity, but switching at
them must be both efficient and safe. Copying weights or allocating memory
through general-purpose OS and driver calls at each boundary would stall every
step, so transfers must instead run in the background while steps execute.
Finally, because runtimes reach boundaries at different times, these transfers
must also be ordered centrally, so that no application grows its GPU footprint
before another releases memory, triggering an out-of-memory (OOM) failure.

\paragraph{Multi-resource contention.}
Partial offloading lets applications execute steps concurrently on shared GPU
compute, CPU cores, and the PCIe link, so GPU memory budgets alone cannot
prevent contention. For instance, even if a policy gives chat enough memory for
its first-token goal, reloading its weights can contend on PCIe with another
runtime's weight streaming, and its prefill can contend on GPU compute with an
in-flight background step. The right trade-off also depends on the user. A user
prioritizing chat decoding would pause the background agent during chat and
reserve chat's memory while idle, closer to
Figure~\ref{fig:motiv-timeline-priority} than
Figure~\ref{fig:motiv-timeline-dynamic}. Therefore, a policy must control when
each step runs, not only how much memory it gets, and users must be able to
(re)configure it for their own goals.

\section{Overview of \sys}
\label{sec:overview}
\label{sec:design-overview}

\begin{figure}[t]
  \centering
  \includegraphics[width=\columnwidth]{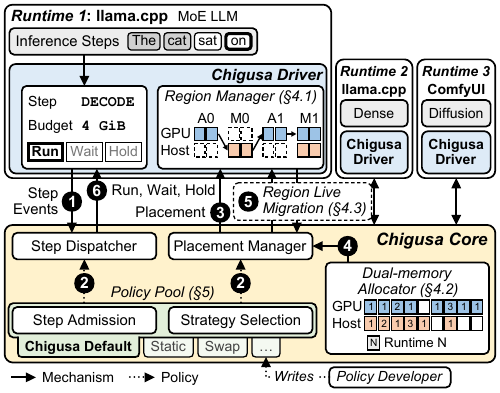}
  \vspace{-0.1in}
  \caption{\protect{The architecture of \sys. A$i$ and M$i$ in the Region
  Manager are the attention and expert weights of layer~$i$.}}
  \label{fig:arch}
  \label{fig:overview}
\end{figure}

\begin{table}[t]
  \footnotesize
  \centering
  \setlength{\tabcolsep}{3pt}
  \begin{tabularx}{\columnwidth}{@{}l >{\raggedright\arraybackslash}X@{}}
    \toprule
    \textbf{Primitive} & \textbf{Description} \\
    \midrule
    \texttt{region\_map(\textit{kind}, \textit{size}, \textit{fd}, \textit{off})} & Map a read-only or read-write region \\
    \texttt{region\_unmap(\textit{r})} & Unmap the region \\
    \texttt{set\_order(\textit{order})} & Residency order of region groups \\
    \texttt{register()} & Register runtime to the core \\
    \midrule
    \texttt{step\_begin(\textit{kind}, \textit{info})} & Report a step, wait for its placement \\
    \texttt{region\_addr(\textit{r}, \textit{tier})} & Address of a GPU or host copy \\
    \texttt{step\_end(\textit{finished})} & Report the completion of a step \\
    \midrule
    \texttt{set\_upcall(\textit{fn})} & Register a core callback \\
    \texttt{release(\textit{r}, \textit{tier})} & Acknowledge \textit{r}'s revocation \\
    \bottomrule
  \end{tabularx}
  \caption{The \sys primitives exposed to runtimes.}
  \label{table:runtime-api}
\end{table}

\begin{lstlisting}[style=cstyle, float=t, captionpos=b,
  escapeinside={(*}{*)}, xleftmargin=1em, numbers=left, numbersep=4pt,
  frame=tb, deletekeywords={register},
  emph={region_map,region_addr,set_order,set_upcall,
    register,step_begin,step_end},
  label=lst:port,
  caption={llama.cpp using the \sys API to run an MoE model.}]
// Load time: regions and allocation ((*\lstsec{sec:design-regions}*), (*\lstsec{sec:design-allocator}*))(*\label{lst:load-first}*)
for (int l = 0; l < L; l++) {
  A[l] = region_map(RO, attn_size, fd, attn_off[l]);
  K[l] = region_map(RW, kv_size, -1, 0); // no file
  M[l] = region_map(RO, moe_size, fd, moe_off[l]);
}
ordered_set<group_t> residency; // {A,K} per layer, then {M}(*\label{lst:order-first}*)
set_order(residency);(*\label{lst:order-last}*)
register();(*\label{lst:load-last}*)
// Run: region live migration ((*\lstsec{sec:design-protocol}*))(*\label{lst:step-first}*)
set_upcall(&wake_engine); // Core calls it to revoke a region
auto begin = [&](step_t kind, const void *info) {(*\label{lst:begin-first}*)
  placement_t p = step_begin(kind, info); // (*\cnum{1}*)..(*\cnum{6}*)
  for (int l = 0; l < L; l++) { // GPU copy if usable
    layer[l].attn.data = region_addr(A[l], tier_of(p, A[l]));
    layer[l].kv.data   = region_addr(K[l], tier_of(p, K[l]));
    layer[l].moe.data  = region_addr(M[l], tier_of(p, M[l]));
  }
};(*\label{lst:begin-last}*)
begin(PREFILL, info);           // Prefill (*\label{lst:prefill}*)
decode(get_batch(prompt, n_prompt));
tok = sample(ctx);
step_end(tok == eos);
while (tok != eos) {            // Decode (*\label{lst:decode}*)
  begin(DECODE, info);
  decode(get_batch(&tok, 1));
  tok = sample(ctx);
  step_end(tok == eos);
}(*\label{lst:step-last}*)
\end{lstlisting}

\sys shares the hardware among GenAI runtimes efficiently by exploiting their
resource elasticity, while preserving each runtime's semantics (model
definitions, kernels, and device execution strategy types).
Figure~\ref{fig:overview} shows its architecture.

\ph{Separation of policy and mechanism.}
\sys provides flexibility in developing policies tailored to each user's
preference. A policy developer can add customized policies into the policy pool.
The \textbf{\sys core} provides dynamic strategy reconfiguration
(\S\ref{sec:design}) and proper multi-resource controls behind a simple policy
interface (\S\ref{sec:scheduling}) to enforce these policies. At each step
boundary, a policy makes two decisions: \textit{strategy selection} sets how
much GPU memory each runtime gets, and \textit{step admission} decides when each
step may run, to reduce the contention of compute and PCIe link bandwidth.

\textbf{Workflow.}
Each \textbf{\sys-compatible runtime} communicates with the core using
hypercall-like primitives (Table~\ref{table:runtime-api}) in
paravirtualization~\cite{xen-sosp2003} implemented by its linked \textbf{\sys
driver}. Listing~\ref{lst:port} shows llama.cpp using them. At load time, the
runtime declares its model state as regions with \texttt{region\_map()}
(\S\ref{sec:design-regions}). Because a device execution strategy applies per
inference step, the runtime reports each step with \texttt{step\_begin()}
\cnum{1}, and the policy makes its two decisions \cnum{2}. The placement manager
turns the selected strategy into a placement of regions on the GPU and host
\cnum{3}, takes free memory from the \textbf{dual-memory allocator} \cnum{4},
and live-migrates the regions with the driver \cnum{5}
(\S\ref{sec:design-protocol}). The step dispatcher then tells the runtime to
run, wait, or hold the step, as the policy admitted it \cnum{6}. The runtime
finds its regions with \texttt{region\_addr()}, computes the step with its own
kernels, and reports its end with \texttt{step\_end()}.

\section{Dynamic Strategy Reconfiguration}
\label{sec:design}

Dynamic strategy reconfiguration turns a policy's memory budget into device
placement across runtimes. It must keep each runtime's own execution strategies
without runtime-specific logic in the core, move memory across runtimes without
overcommitting the GPU, and apply placement changes safely with minimal stall.
\sys achieves these by decoupling placement from runtime semantics
(\S\ref{sec:design-regions}), managing all GPU and host memory lightly to
reassign it across runtimes (\S\ref{sec:design-allocator}), and live migrating
runtime memory at step boundaries (\S\ref{sec:design-protocol}).

\subsection{Runtime Memory Regions}
\label{sec:design-regions}

\begin{figure}[t]
  \centering
  \includegraphics[width=\columnwidth]{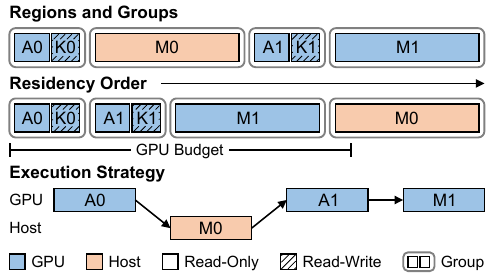}
  \vspace{-0.1in}
  \caption{\protect{ Regions of a two-layer MoE model in llama.cpp
  (Listing~\ref{lst:port}): attention weights (A), KV cache (K), and experts
  (M). The core keeps the longest fitting prefix of the residency order on the
  GPU, leaving M0 on the host for CPU execution.}}
  \label{fig:regions}
\end{figure}

A device execution strategy largely follows where model state lives. Transparent
paging and swapping~\cite{cuda-uvm,nixie-osdi2026,gvm-asplos2027} lack
visibility into model state and cannot express partial CPU execution or
semantic-aware weight streaming. However, runtimes differ in model formats and
state layouts, so the core must represent various strategies in a general way.
The core therefore controls only the placement of model states, leaving how to
compute on it to each runtime.

\sys captures this with \textit{regions}, runtime-defined units that are either
read-only \textit{weight} regions or read-write \textit{state} regions such as a
KV cache. A runtime declares \textit{region groups} for regions that must move
together, such as a layer's attention weights and KV cache, and specifies a
\textit{residency order} to prioritize which groups stay on the GPU. Given a
policy's GPU budget (\S\ref{sec:sched-interface}), the core keeps the longest
fitting prefix of this order on the GPU.

Figure~\ref{fig:regions} and Listing~\ref{lst:port} show a two-layer MoE runtime
that prefers offloading experts to the CPU. At load time
(lines~\ref{lst:load-first}--\ref{lst:load-last}), it creates each layer's
regions with \texttt{region\_map()} and calls \texttt{set\_order()} to place
attention and KV-cache groups ahead of experts. Under the budget shown, M0 does
not fit and stays on the host. During execution, the runtime locates each tensor
via \texttt{region\_addr()} and computes M0 on the CPU without the core knowing
the model layout. A runtime may call \texttt{set\_order()} again at any time,
for example, to keep the currently popular experts on the GPU as expert-caching
runtimes do~\cite{moe-infinity-arxiv,hybrimoe-dac2025}.

\subsection{Dual-memory Allocator}
\label{sec:design-allocator}

Strategy reconfiguration reassigns physical memory across runtimes, so the core
must know which memory each runtime holds and which is free. Runtimes allocating
through the GPU driver or OS cannot guarantee this. For example, when ComfyUI
frees a tensor, its PyTorch caching allocator keeps the memory for reuse instead
of returning it to the driver, so another runtime cannot use it. \sys therefore
comes with a dual-memory allocator, a lightweight layer over the GPU driver and
OS allocators that allocates GPU and host memory in blocks. On
\texttt{region\_map()}, the \sys driver reserves only a fixed virtual address
range without physical backing, keeping tensor pointers unchanged. The core
\emph{grants} blocks to a runtime, whose driver maps them into a region's range,
and \emph{revokes} them once the runtime stops using that region copy
(\S\ref{sec:design-protocol}). Because we have fixed-size blocks, a block
revoked from one region can back a region of any size in any runtime. We show in
Section~\ref{sec:eval-overhead} that the internal fragmentation is minimal. With
all blocks allocated by the core, the core knows each runtime's usage and can
fill the GPU to the placement's budget without overcommitting it. Since host
memory is allocated the same way, a read-only weight region on the GPU can keep
a valid host copy in idle pinned memory, which we call a \emph{host spare}. When
a strategy moves such a region off the GPU, the core revokes its GPU copy
without copying it out. Policies set how much host memory spares may use
(\S\ref{sec:sched-interface}).

\subsection{Region Live Migration}
\label{sec:design-protocol}

\begin{figure}[t]
  \centering
  \includegraphics[width=\columnwidth]{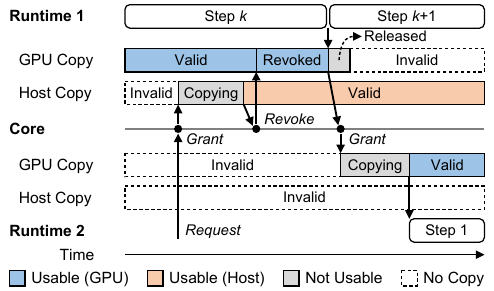}
  \vspace{-0.1in}
  \caption{\protect{Live migration of Runtime~1's regions from the GPU to the
    host, freeing GPU memory for Runtime~2 (not to scale).}}
  \label{fig:protocol}
\end{figure}

Because execution strategies apply per step (\S\ref{sec:overview}), \sys
migrates regions in the background and switches a runtime's copies only at its
step boundaries. Figure~\ref{fig:protocol} walks through Runtime~1 moving its
weight regions from the GPU to the host on a full GPU, freeing GPU memory for
Runtime~2's regions. Initially, Runtime~1 runs step~$k$ on the \emph{Valid} GPU
copies, which contain the regions' complete content, while the host copies have
no memory and are \emph{Invalid}. When Runtime~2's request arrives, the core
grants free host memory to the host copies, which are \emph{Copying} while the
driver transfers the content in. Only once the host copies are \emph{Valid} does
the core revoke the GPU copies. No new step may use \emph{Revoked} copies, but
step~$k$ keeps using them until it ends, and step~$k{+}1$ starts on the
\emph{Valid} host copies without waiting. Before the release, the core can
cancel a revoke if a newer placement needs the copy again, restoring it to
\emph{Valid}. At the step boundary, Runtime~1 releases the \emph{Revoked}
copies. A \emph{Released} copy must not be used by any step, and it becomes
\emph{Invalid} once its final changes, if any, are written out. Because weight
regions are read-only, their GPU memory is free immediately for the core to
grant to Runtime~2. Since the core grants only free memory, the GPU is never
overcommitted, even mid-migration. Runtime~2 starts its first step once its
copies are \emph{Valid}.

Writable state such as the KV cache cannot be copied ahead, because the running
step modifies it. The core therefore revokes its old copy first, and the next
step waits at the step boundary while the \emph{Released} copy's content moves
to the new copy. The wait is short because, in typical on-device use, the KV
cache is small relative to the weights. For long contexts or occasional large
batches, iterative copying of dirty
state~\cite{llumnix-osdi2024,vm-live-migration-nsdi2005} could shorten it
further, which we leave as future work.

\section{Scheduling in \sys}
\label{sec:scheduling}

We next present \sys's policy interface (\S\ref{sec:sched-interface}) and
example policies (\S\ref{sec:sched-examples}), leveraging the
runtime-cooperative dynamic strategy reconfiguration.

\subsection{Policy Interface and Resource Control}
\label{sec:sched-interface}

Partial offloading spans GPU compute, GPU and host memory, and PCIe, which must
be managed jointly to meet application goals. Nevertheless, no single policy
fits every user, as workload demand and goals vary. \sys therefore supports
custom policies through a single callback, \texttt{schedule(Event, Context)}
$\rightarrow$ \texttt{Plan}. The core invokes \texttt{schedule} when a step or
request starts or ends, a runtime joins or leaves, or an idle timeout expires.
From runtime status reports, \texttt{Context} exposes a global view of all
applications, including activeness, current step phase, and past placement and
timing history. \texttt{Plan} sets two per-application fields:

1)~\textbf{Memory budget} specifies a GPU memory budget and a host spare budget
(\S\ref{sec:design-allocator}). While each runtime chooses its strategy type,
the GPU budget selects the concrete strategy by setting how many regions stay on
the GPU. The host spare budget caps each application's host spares, clean host
copies of weight regions also on the GPU (\S\ref{sec:design-allocator}),
deciding which applications keep them when pinned memory is tight.
2)~\textbf{Step admission} decides when an application's next step may start,
and the core's step dispatcher enforces it. Three rules govern admission:
\textit{Run} starts immediately on the current placement while reconfiguration
runs in the background, \textit{Wait} delays until reconfiguration to the new
budget finishes, and \textit{Hold} pauses dispatch until a later plan lifts it.
\textit{Run} avoids delay, \textit{Wait} trades a later start for a faster step
with more GPU memory, and \textit{Hold} keeps a heavy background step from
contending with an urgent one for GPU compute and PCIe.

One plan jointly controls each step's spatial shape (memory placement) and
temporal execution timing. A policy can also update two per-application
settings on any event: PCIe priority, which orders link transfers, and idle
timeout. Once an application has no active step for its timeout, the core raises
an idle-timeout event so the policy can replan. Regardless of the policy, the
core enforces safety and fault-isolation invariants.
It never overcommits managed GPU memory, preventing OOM and thrashing, and never sets a budget below an application's minimum GPU requirement such as its CUDA context.
It switches region copies only at step boundaries (\S\ref{sec:design-protocol}) and terminates any unresponsive runtime that stops releasing revoked copies.

\subsection{Policy Examples}
\label{sec:sched-examples}

\begin{lstlisting}[style=cstyle, language=Python, float=t, captionpos=b,
  escapeinside={(*}{*)}, xleftmargin=1em, numbers=left, numbersep=4pt, frame=tb,
  emph={schedule,should_hold,get_standby,mem_requirement,alloc_remaining,alloc_host_spare,fits,WAIT,HOLD,RUN},
  label=lst:default-policy,
  caption={\sys's default policy in Pythonic form}]
def schedule(event: Event, ctx: Context) -> Plan:
  plan = Plan()
  # Memory budget, interactive apps first
  for a in ctx.apps_by_priority():
    if a.interactive and a.idle:
      # Standby: least memory that still meets its deadline
      plan.budget[a] = get_standby(a, ctx)(*\label{ln:standby}*)
    else:
      # Phase-aware memory budgeting
      plan.budget[a] = a.mem_requirement(a.next_phase)(*\label{ln:phase}*)
  # GPU memory left over goes to background apps
  plan.alloc_remaining(ctx.background_apps())(*\label{ln:remaining}*)

  # Lowest priority app gets host spare first
  plan.alloc_host_spare(reversed(ctx.apps_by_priority()))(*\label{ln:spare}*)

  # Step admission
  for a in ctx.apps():
    if a.interactive:
      plan.admit[a] = WAIT   # wait for its weights(*\label{ln:wait}*)
    elif should_hold(a, ctx):(*\label{ln:hold}*)
      plan.admit[a] = HOLD   # SLO-aware
    else:
      plan.admit[a] = RUN
  return plan

def should_hold(a: App, ctx: Context) -> bool:(*\label{ln:should-hold}*)
  # A higher interactive app is within its deadline
  # and a's next step does not fit in its slack
  return any(x.interactive and x.in_deadline_span()
             and not fits(a.next_step, x.slack)
             for x in ctx.above(a))
\end{lstlisting}

This interface expresses both existing GPU-sharing baselines and custom
policies, illustrated below with two baselines and \sys's default policy
(details in Appendix~\ref{app:policies}).

\ph{Static partitioning.}
The policy fixes each GPU budget at join time and always returns \textit{Run},
like static layer counts.

\ph{Nixie-style~\cite{nixie-osdi2026} model swapping.} The priority-based
variant keeps only the highest-priority active model on the GPU and moves all
others to the host. The top application's steps \textit{Wait} for its full model
on the GPU, lower-priority ones \textit{Hold}, and a zero idle timeout releases
memory once idle. An MLFQ variant demotes priority from \texttt{Context}'s
timing history.

\ph{\sys default policy.} \sys's default policy
(Listing~\ref{lst:default-policy}) uses \texttt{Context}'s step phases and
timing history to improve on both baselines: 1)~\textbf{Phase-aware memory
budget} (line~\ref{ln:phase}). Each active application receives its next phase's
working set rather than peak memory. For example, image VAE decoding needs far
less GPU memory than denoising, freeing the surplus for other applications.
2)~\textbf{Standby memory} (line~\ref{ln:standby}). An idle interactive
application retains only enough GPU memory to keep its next request's transfer
to the GPU (line~\ref{ln:wait}) within its first-token goal, freeing the rest
for background applications. 3)~\textbf{Leftover memory}
(lines~\ref{ln:remaining}--\ref{ln:spare}). Any remaining GPU memory goes to
background applications. Host spares go to the lowest-priority applications
first, whose regions leave the GPU first, avoiding transfers to the host when
they do. 4)~\textbf{SLO-aware admission} (lines~\ref{ln:hold}
and~\ref{ln:should-hold}). The policy applies \emph{Hold} to a background step
when a higher-priority interactive application is within its deadline and lacks
slack for it. For instance, it pauses image denoising with \emph{Hold} while
chat awaits its first token.

Beyond the plan, the policy prioritizes PCIe transfers so interactive weights
transfer to the GPU first. Interactive applications use a zero idle timeout,
becoming idle whenever no request is active. Background idle timeouts exceed
typical pauses, so an agent awaiting a tool call keeps its memory. Each workload
in Section~\ref{sec:eval} configures this policy's goals (priority, deadlines,
percentiles) and settings listed in Appendix~\ref{app:policies}.

\section{Implementation}
\label{sec:impl}

We implement \sys in about 29K lines of Rust, excluding the Nixie
code~\cite{nixie-osdi2026} we build on. The core is a userspace daemon
communicating with runtimes over a Unix domain socket and shared memory. The
driver builds on Nixie's in-process shim and reuses only its CUDA allocation
interceptor and its copy engine, which utilizes both PCIe directions
simultaneously through two opposite-direction CUDA streams. Everything else,
including the dual-memory allocator, regions, live migration, the copy queue,
and scheduling, is built from scratch. We used Claude Code to assist in developing
the artifact. We manually planned, checked, and inspected the correctness- and
performance-critical code, and developed various tiers of tests and logging
tools so that a human can confirm that the system behavior matches our
description.

\ph{Dual-memory allocator.} The core manages GPU memory in 8~MiB blocks via CUDA
virtual memory~\cite{cuda-vmm} and host memory in 2~MiB blocks inside one
shared-memory file (\texttt{memfd}), exporting their handles ahead of time via
\texttt{cuMemExportToShareableHandle} and the \texttt{memfd}. Granting and
revoking update only block metadata while the driver remaps each region's fixed
virtual address range. The driver uses Nixie's allocation interceptor to route
every runtime GPU allocation of at least 2~MiB, both region memory
(\texttt{region\_map()}) and scratch buffers outside regions, through these
blocks, leaving 512~MiB of GPU memory for CUDA contexts and smaller allocations.
Because GPU blocks stay mapped and host copies stay pinned instead of returning
to the driver or OS, transfers never wait on GPU frees or host pinning. This
optimization results in 1.5--1.7$\times$ effective PCIe bandwidth utilization
improvements. The tradeoffs to this benefit are internal fragmentation of at
most one block per region, which is small next to multi-GiB models, and pinned
host memory that the OS cannot reclaim. The policy's host spare budget caps the pinned
memory, trading host memory against faster transfers.

\ph{Transfers and PCIe priority.} Each driver runs region copies in-process on
Nixie's copy engine, preserving runtime-specific ordering (such as copying out a
KV cache only after the kernels that write it) and keeping copy faults out of
the core. The core's copy queue issues transfers to the GPU runtime by runtime
in priority order so interactive weights move first, while any copy already in
flight runs to completion. A policy can also pause other applications' transfers
until an interactive application's weights arrive. Weights that a runtime
streams itself during a step bypass this queue and are controlled by step
admission (the \emph{Hold} rule).

\ph{Runtime integrations.} Each adapter places step boundaries where no GPU work
is in flight. In llama.cpp~\cite{llama-cpp}, a step is one micro-batch
(\texttt{ubatch}) graph, and fixed region virtual addresses keep captured CUDA
graphs valid as blocks remap beneath them. In both diffusion runtimes, a step is
one model pass (the text encoder, one denoising step, or the VAE decoder), and
long denoising passes can be split further every few transformer blocks, which
we enable in ComfyUI~\cite{comfyUI}. In stable-diffusion.cpp
(sd.cpp)~\cite{sd-cpp}, the adapter streams host-resident segments through a
staging buffer, whereas in ComfyUI the driver replaces its
\texttt{comfy-aimdo}~\cite{comfy-aimdo} memory manager.

\section{Evaluation}
\label{sec:eval}

We evaluate \sys on a workstation-class GPU and a consumer GPU with 4 workloads
on top of 8 models and 3 runtimes. Our key findings are:
\begin{itemize}[nosep,leftmargin=*]
  \item Compared with the best transparent solution, \sys \emph{simultaneously}
reduces interactive latency by 1.7$\times$ on average and improves background
throughput by 1.45$\times$ on average across four workloads
(\S\ref{sec:eval-e2e}), and all \sys components contribute to the improvement
(\S\ref{sec:eval-ablation}).
  \item The policy interface can express a range of policies satisfying various
performance goals (\S\ref{sec:eval-policy}).
  \item With dynamic strategy reconfiguration, \sys greatly reduces stalls for
GPU memory and improves multiple applications together (\S\ref{sec:eval-case}).
  \item \sys's coordination comes with low overhead with modest changes to
runtimes (\S\ref{sec:eval-overhead}).
\end{itemize}

\begin{figure*}[t]
  \centering
  \includegraphics[width=\textwidth]{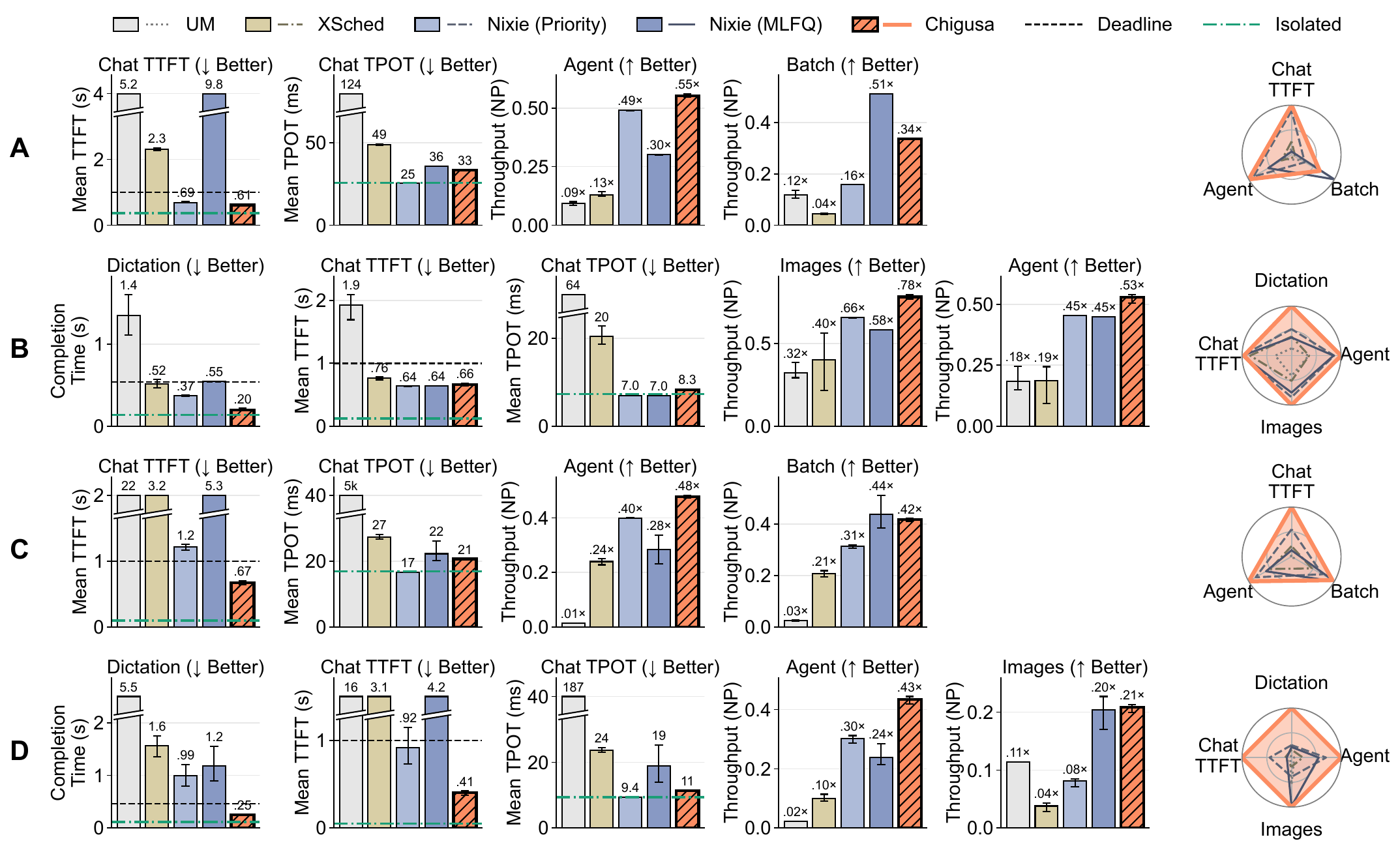}
  \vspace{-0.1in}
  \caption{End-to-end results. Workloads A and B run on the A40, and C and D on
  the RTX 4090. In each row, bar plots are ordered from left to right by
  descending application priority. Chat TPOT has no deadline since all systems but
  UM decode faster than reading speed ($\leq$49~ms per token). In the spider graph, results are normalized to the system with the
  best performance on each axis (chat TPOT is omitted).}
  \label{fig:eval-e2e}
\end{figure*}

\subsection{Methodology}
\label{sec:eval-setup}

\ph{Testbeds.} We evaluate \sys on two machines with PCIe~4.0$\times$16 GPUs and
a 56~GiB cap on the host memory the applications may use. The first machine
pairs an NVIDIA A40 GPU (48~GB) with an Intel Xeon Gold 6330 CPU and runs
CUDA~13.2, and the second pairs an NVIDIA RTX 4090 GPU (24~GB) with an Intel
Core i9-13900K CPU and runs CUDA~13.0. The A40 has the same chip and 48~GB of
memory as the RTX A6000 workstation GPU~\cite{nvidia-ga102}. \sys does not
manage CPU cores, so we give each application its own cores. Advanced
coordination of CPU cores and host memory bandwidth is left as future work.

\ph{Workloads.} We construct four concurrent workloads (two per machine) whose
aggregate models require 1.4--1.8$\times$ the GPU memory, combining five
trace-driven applications: \emph{chat} (WildChat~\cite{wildchat} conversations),
a \emph{coding agent} (OpenHands~\cite{openhands} trajectories on
SWE-Gym~\cite{swe-gym} issues), \emph{batch} (long WildChat prompts),
\emph{image generation} (DiffusionDB~\cite{diffusiondb} prompts), and
\emph{dictation} (push-to-talk LibriSpeech~\cite{librispeech} clips that trigger
a chat turn or agent task once transcribed). The applications run eight models
from 1.7B to 30B
parameters~\cite{gemma3-technical-report-arxiv,ministral3,qwen25,gemma4,qwen3-technical-report-arxiv,gpt-oss,qwen3-asr-arxiv,z-image},
covering dense and MoE LLMs, an ASR model, and a diffusion model, on
llama.cpp~\cite{llama-cpp}, ComfyUI~\cite{comfyUI}, and sd.cpp~\cite{sd-cpp}.
Workloads~A (A40) and C (RTX 4090) run foreground chat and coding-agent
applications with background batch jobs. Workloads~B (A40) and D (RTX 4090) run
dictation, chat, coding agent, and image generation, testing both priority
orders (foreground images in B, foreground agent in D).
Appendix~\ref{app:workloads} lists each workload's models, request counts, and
request timing. All systems run identical binaries, models, and flags, with
outputs fixed to their recorded lengths, for three 300~s runs.

\ph{Baselines.} We compare \sys against four approaches. \textbf{UM} places all
applications on CUDA unified memory~\cite{cuda-uvm} so the driver pages weights
on demand. \textbf{XSched}~\cite{xsched-osdi2025} adds priority-based GPU
scheduling with preemption atop UM. \textbf{Nixie}~\cite{nixie-osdi2026}
time-slices the GPU by swapping the scheduled application's entire model into
GPU memory; we port both its fixed-priority and MLFQ schedulers to CUDA~13. We
omit runtimes' built-in adaptive
offloading~\cite{llama-cpp-fit,ollama,comfy-aimdo}, which takes free GPU memory
greedily regardless of priority (\S\ref{sec:motiv-challenges}).

\ph{Metrics.} For interactive applications, a chat turn's first token is due 1~s
after it is sent (TTFT), and a dictation clip's transcript is due within
4$\times$ its solo transcription time from push-to-talk release to transcript
return. Figure~\ref{fig:eval-e2e} reports absolute means (TTFT in s, TPOT in ms,
and dictation completion time in s), while Figure~\ref{fig:eval-case-alloc-lat}
plots each chat first token and dictation clip's latency divided by its
deadline. For agent, batch, and images, throughput is measured through
\emph{normalized progress}~\cite{eyerman-micro2008}, the work completed per
pending second relative to running alone (1 matches solo speed). Its detailed
calculation rule is in Appendix~\ref{app:metrics}. Every system replays the same
trace for 300~s, and all requests arrive within this window. A request still
unanswered at the end of the run is timed up to the end, so its latency, and the
mean, is a lower bound that can only favor slower systems. Throughput credits
work done within 300~s, including partial credit for cut-off requests, so no
system gains by leaving long requests unfinished or loses credit when one
straddles the cutoff. Dividing by pending time excludes idle periods such as the
agent's tool pauses.

\subsection{End-to-end Performance}
\label{sec:eval-e2e}

Figure~\ref{fig:eval-e2e} shows that in most scenarios, \sys reduces interactive
latency and improves background throughput at the same time. Against Nixie
(Priority), the lowest-latency transparent baseline, \sys cuts interactive
latency (chat first-token and dictation) by 1.7$\times$ and raises background
throughput by 1.45$\times$, taking the geometric mean within each workload and
then across workloads. Chat decoding is slightly slower (under 10~ms per token),
as Nixie (Priority) gives chat exclusive GPU access. For the baselines, UM
thrashes and slows every application. XSched prioritizes the compute of
interactive applications, but UM causes it to suffer from the same thrashing
problem. Nixie's priority version attempts to prioritize the interactive
applications, thus causing the starvation of the background ones. Its MLFQ
version swaps frequently under high load, despite its fast
context switches.

On A40, for Workload~A, chat responds as quickly as under Nixie (Priority),
while batch jobs achieve about 2$\times$ the throughput because \sys keeps them
running partly from the host instead of holding them whenever chat or the agent
is active. Nixie (MLFQ) reaches even higher batch throughput, but only by
demoting chat to about a 10~s first-token latency. On Workload~B, dictation
finishes nearly 2$\times$ faster than under Nixie (Priority), while images and
the agent also achieve higher throughput. Under Nixie (Priority), dictation must
wait for an ongoing image step to yield the GPU, whereas \sys lets it run
immediately. Chat first-token latency matches Nixie (Priority), while Nixie
(Priority) decodes slightly faster because it gives chat exclusive access to the
GPU. However, this small gap (under 10~ms per token) enables more applications
to make progress simultaneously.

On the RTX~4090, \sys's advantage grows. With a larger oversubscription amount,
fewer models fit simultaneously, so Nixie (Priority) more often forces arriving
requests to wait for a whole-model swap, whereas \sys can transfer less by
leaving a larger standby amount and doing more offloaded executions. On
Workload~C, \sys cuts chat first-token latency nearly in half compared to Nixie
(Priority) while delivering higher throughput for both background applications.
On Workload~D, dictation is about 4$\times$ faster and chat about 2$\times$
faster, again with higher background throughput. Two nuances follow from the
workload setup. On Workload~D, images receive little throughput under every
system because they hold the lowest priority on the smaller GPU. Nixie (MLFQ)
matches \sys on Workload~D images and Workload~C batch, but again at the cost of
chat's latency several times higher.

We also measured static offloading policies on \sys that fix each application's
GPU memory for the whole run, splitting it either equally or by priority (full
results in Appendix~\ref{app:static}). Because demand on a personal device keeps
shifting, a fixed split strands idle GPU memory while active applications stay
offloaded. Splitting by priority keeps lower-priority applications heavily
offloaded, whereas splitting equally slows higher-priority interactive ones.

\subsection{Policy Expressivity}
\label{sec:eval-policy}

\begin{figure}[t]
  \centering
  \begin{subfigure}{\columnwidth}
    \centering
    \includegraphics[width=0.957\columnwidth]{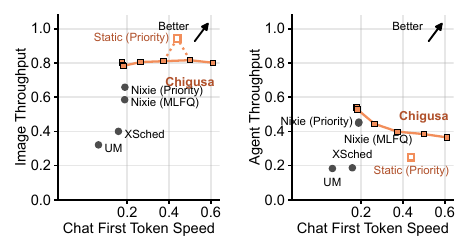}
    \caption{Image and Agent throughput vs Chat first token speed.}
    \label{fig:eval-pareto-ttft}
  \end{subfigure}
  \begin{subfigure}{\columnwidth}
    \centering
    \includegraphics[width=\columnwidth]{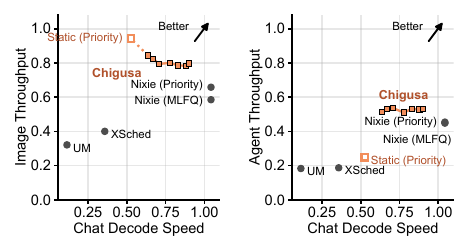}
    \caption{Image and Agent throughput vs Chat decode speed.}
    \label{fig:eval-pareto-tpot}
  \end{subfigure}
  \vspace{-0.1in}
  \caption{Trade-offs between the chat and the background apps on Workload B.
  Performance is normalized to standalone. The hollow square is a static policy
  written for \sys, and dotted lines mark where it extends the frontier.}
  \label{fig:eval-pareto}
\end{figure}

Figure~\ref{fig:eval-pareto} shows how a developer can use \sys's policy
interface to tune trade-offs by varying chat's deadline goals in one policy.
Figure~\ref{fig:eval-pareto-ttft} shows how \sys performs when we vary the
deadline of the first token. A tighter deadline keeps more idle chat memory on
the GPU, cutting transfer time before the first token at the lowest-priority
agent's expense. The image performance stays steady because it is of higher
priority than the agent and thus is offloaded less. Meanwhile, the dictation and
chat decode performance (not shown) are unaffected and meet all deadlines.

In Figure~\ref{fig:eval-pareto-tpot}, we fix the first-token deadline and vary
the time-per-output-token (TPOT) goal from 1.1$\times$ to 5$\times$ chat's
isolated TPOT (8--37~ms). This goal controls whether the step dispatcher
throttles background steps during chat decoding. Because an image denoising step
takes much longer than a chat decode step, running them simultaneously slows
chat decoding significantly. Tightening the TPOT goal therefore throttles more
image steps and modestly reduces image throughput. Agent throughput barely
changes because its decode steps are short enough to fit within the TPOT goal.

Although more Pareto-efficient than the baselines, this parameter sweep is not
\sys's complete frontier because users can also write different policies. For
instance, Nixie achieves near isolated performance for chat TPOT because it has
exclusive access to the GPU. \sys's Nixie-equivalent policy can also achieve a
similar point on the plot. Likewise, Static (Priority) on \sys fixes each
application's GPU memory by priority so dictation, chat, and image stay fully
resident. It achieves higher image throughput than any point in the sweep and
extends the frontier on the image panels (dotted lines), but forces the agent
mostly onto the host at much lower throughput and slows chat decoding, and
cannot adapt to dynamic resource demands.

\ph{Choosing a policy in practice.} On a personal device, selecting a policy is
infrequent and coarse-grained. Users install new applications relatively
infrequently, so a policy needs revisiting only when the application set
changes. The main inputs, which applications matter most and how fast each must
respond, are preferences users already know. Despite dynamic workloads,
applications exhibit recurring execution
phases~\cite{edoctor-nsdi2013,dhodapkar-micro2003,sherwood-isca2003,lau-ispass2005},
so the default policy learns per-phase step times online. Automatically tuning
policies is beyond the scope of this work.

\subsection{Multiprogramming Capability}
\label{sec:eval-case}

\begin{figure}[t]
  \centering
  \begin{subfigure}{\columnwidth}
    \centering
    \includegraphics[width=\columnwidth]{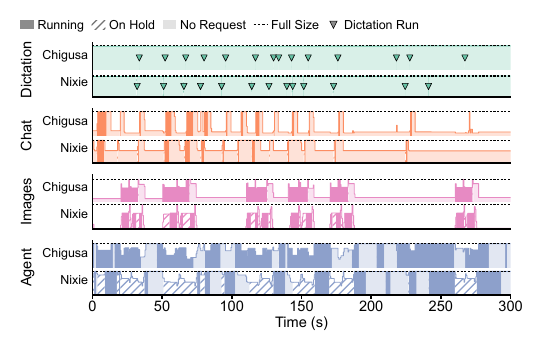}
    \caption{GPU memory of each application.}
    \label{fig:eval-case-alloc-mem}
  \end{subfigure}
  \begin{subfigure}{\columnwidth}
    \centering
    \includegraphics[width=\columnwidth]{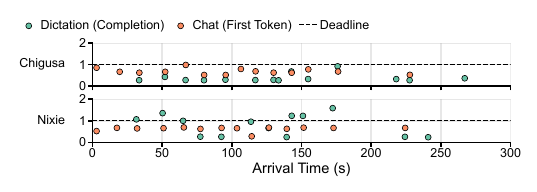}
    \caption{Latency of dictation and chat TTFT normalized by deadline.}
    \label{fig:eval-case-alloc-lat}
  \end{subfigure}
  \vspace{-0.1in}
  \caption{Timeline of one run of Workload B under \sys and Nixie. (a) Each application's GPU memory over time and its activeness. (b) Each chat request's first token and dictation clip's latency divided by its deadline.}
  \label{fig:eval-case-alloc}
\end{figure}

Figure~\ref{fig:eval-case-alloc-mem} compares each application's GPU memory over
one run of Workload~B under \sys and Nixie. Because Nixie runs each model either
fully on the GPU or not at all, its requests spend 49\% of their time waiting
for memory, compared to only 1\% under \sys. Long requests suffer most, with the
agent waiting 56\% of its time and images 39\%. \sys avoids these stalls by
starting a step once an application holds its minimum memory, running offloaded
weights from the host while they move in. Under Nixie's one-at-a-time sharing,
one application's gain is another's loss, whereas dynamic offloading improves
multiple applications at once. When chat is idle, \sys shrinks it to a standby
budget of about 2~GiB so that moving back still meets the first-token deadline.
Splitting the freed memory between images and the agent lets both offload less
and progress together, raising both throughputs (Figure~\ref{fig:eval-e2e}) at
a small cost to chat decoding.

Finally, Nixie makes dictation wait for ongoing large image kernels to finish
before executing, even though dictation has the highest priority and its memory
stays resident. This inflates dictation latency and causes frequent deadline
misses (Figure~\ref{fig:eval-case-alloc-lat}), whereas \sys runs dictation
immediately.

\subsection{Effectiveness of \sys Components}
\label{sec:eval-ablation}

\begin{figure*}[t]
  \centering
  \includegraphics[width=\textwidth]{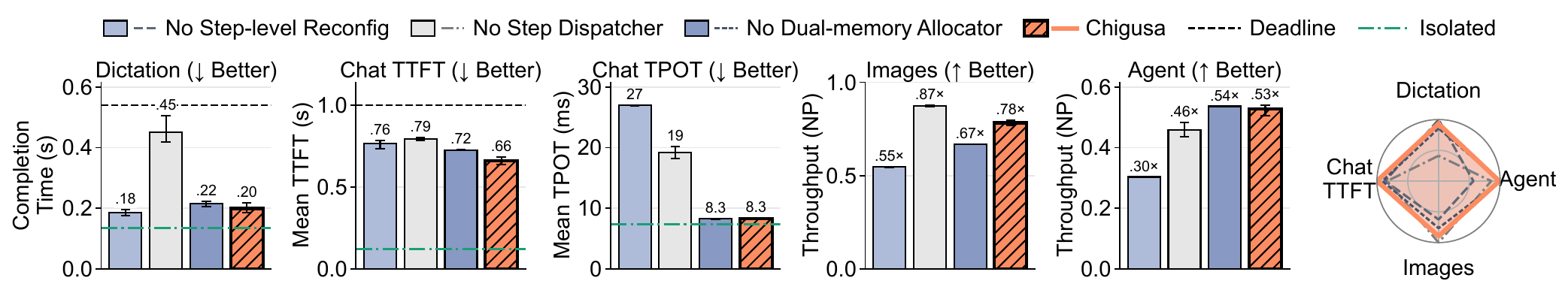}
  \vspace{-0.1in}
  \caption{Ablation (Workload B). No Step-level Reconfig: applying reconfiguration only at request boundaries. No Step Dispatcher: running every step immediately. No Dual-memory Allocator: runtimes allocate host and GPU memory independently without the \sys allocator.}
  \label{fig:eval-ablation}
\end{figure*}

Figure~\ref{fig:eval-ablation} removes one \sys component at a time from the
Workload~B policy in Figure~\ref{fig:eval-e2e}. The ablation results of other
workloads are available in Appendix~\ref{app:ablation}. Overall, removing any
component causes at least one application to perform much worse or incur
priority inversion.

\ph{No Step-level Reconfiguration.} Applying rules only at request boundaries
prevents GPU memory from shifting while long requests are in flight. Chat then
decodes with part of its weights on the host, more than tripling TPOT, and both
image and agent throughput drop sharply. Because requests last seconds to
minutes, memory must move at step boundaries to follow the workload.

\ph{No Step Dispatcher.} Running every step immediately lets long image and
agent steps contend on the GPU with concurrent interactive work, more than
doubling both dictation completion time  and chat decode latency. Briefly
holding background steps protects interactive latency at a modest cost to image
throughput.

\ph{No Dual-memory Allocator.} The dual-memory allocator prevents host-to-GPU
copies from contending with GPU memory releases and avoids extra pinning time on
GPU-to-host transfers. In Workload~B, image generation benefits because ComfyUI
(PyTorch) uses pageable host memory, so pinning its copies speeds up host-to-GPU
transfers and raises throughput from 0.67$\times$ to 0.78$\times$
(Figure~\ref{fig:eval-ablation}). Dictation, chat, and the agent barely change
because llama.cpp already pins host memory, leaving only release contention that
slows copies with little latency impact. In other workloads
(Appendix~\ref{app:ablation}), the allocator shows more significant benefits.

\subsection{Overhead}
\label{sec:eval-overhead}

\begin{table}[t]
  \centering
  \small
  \caption{Overhead of \sys when each model runs alone, relative to its upstream
  runtime. Time is the mean TPOT for LLMs, the median latency for ASR, and the
  mean time per image. Memory is the extra peak GPU memory.}
  \label{tab:eval-overhead}
  \setlength{\tabcolsep}{4pt}
  \begin{tabular}{@{}lllrr@{}}
    \toprule
    GPU & Runtime & Model & Time & Memory (GiB) \\
    \midrule
    A40 & llama.cpp & gpt-oss-20b (MoE) & +4\% & +0.7 \\
        & & Qwen3-ASR-1.7B & +6\% & +0.6 \\
        & ComfyUI & Z-Image-Turbo & +3\% & +1.6 \\
    \midrule
    4090 & llama.cpp & Qwen2.5-7B (dense) & +0\% & +0.6 \\
        & & gpt-oss-20b (MoE) & +0\% & +0.8 \\
        & & Qwen3-ASR-1.7B & $-$2\% & +0.6 \\
        & sd.cpp & Z-Image-Turbo & +6\% & +1.1 \\
    \bottomrule
  \end{tabular}
\end{table}

\begin{table}[t]
  \centering
  \small
  \caption{Lines of code for runtimes to integrate \sys.}
  \label{tab:eval-loc}
  \begin{tabular}{@{}lrrr@{}}
    \toprule
    Component & llama.cpp & sd.cpp & ComfyUI \\
    \midrule
    Core communication & 395 & 99 & 313 \\
    Memory regions & 631 & 823 & 212 \\
    Model execution & 440 & 372 & 227 \\
    \midrule
    \textbf{Total} & \textbf{1,466} & \textbf{1,294} & \textbf{752} \\
    \underline{Portion of code base} & \underline{0.41\%} & \underline{1.34\%} &
    \underline{0.26\%} \\
    \bottomrule
  \end{tabular}
\end{table}

Table~\ref{tab:eval-overhead} compares each model running alone with and without
\sys. The slowdown is at most 6\%. This is mainly caused by the extra time a
runtime spends communicating with the core at step boundaries. For GPU memory
footprint, \sys adds 0.6--1.6~GiB per model, partly from the core's CUDA context
for the dual-memory allocator and the uniform block sizes. Since they do not
shrink proportionally with the model size, the small ASR model incurs the
highest relative overhead. There is also runtime-specific extra memory such as
larger buffers for separate regions.

Table~\ref{tab:eval-loc} shows the lines of code needed to integrate a new
runtime to \sys, totalling 0.26--1.34\% of each code base. We exclude the GGML
library~\cite{ggml} when counting the original code base size. Memory region
creation is the largest change required in the two C++ runtimes, which split
upstream arena allocations into movable regions, while ComfyUI's main addition
is the Python binding of the driver.

\section{Related Work}
\label{sec:related}

\ph{GPU sharing.} GPU sharing systems multiplex the GPU across multiple
applications. This includes enabling kernels of multiple processes to run
concurrently \cite{mps} or preempting or interleaving kernels to prioritize
latency-critical work
\cite{reef-osdi2022,orion-eurosys2024,xsched-osdi2025,lithos-sosp2025}. Recent
transparent memory-centric systems also consider memory oversubscription
\cite{cuda-uvm}, or co-design memory scheduling with GPU time-slicing
\cite{nixie-osdi2026,gvm-asplos2027}. Though not transparent, \sys needs only a
narrow interface from inference runtimes, through which they use the host to
alleviate the GPU's resource pressure.

\ph{Device execution strategies of ML inference.} To accommodate large models on
low-tier or consumer-grade GPUs, inference runtimes propose various ways to
leverage host resources. Runtimes offload layers
\cite{llama-cpp,hetegen-mlsys2024}, stream weights from host memory or flash
storage
\cite{flexgen-icml2023,deepspeed-inference-sc2022,llm-in-a-flash-acl2024,moe-lightning-asplos2025},
compute cold neurons, attention, or experts on the CPU
\cite{powerinfer-sosp2024,neo-mlsys2025,ktransformers-sosp2025,fiddler-iclr2025,hybrimoe-dac2025},
cache popular experts \cite{moe-infinity-arxiv,moe-offloading-arxiv}, or adapt
to free memory \cite{freetoken-arxiv,comfy-aimdo,ollama}. \sys identifies
multi-resource scheduling opportunities by leveraging strategy reconfiguration
to create elasticity of each runtime's resource use. These strategies are
complementary to \sys, which coordinates them through regions and residency
orders, so a more efficient strategy speeds up its application under every
assigned GPU budget.

\ph{Multi-model inference serving.} In datacenters, multiple models are served
by whole-model swapping
\cite{clockwork-osdi2020,pipeswitch-osdi2020,serverlessllm-osdi2024,blitzscale-osdi2025}
or by colocating models and adapters in one engine
\cite{alpaserve-osdi2023,muxserve-icml2024,aegaeon-sosp2025,slora-mlsys2024,dlora-osdi2024},
some with elastic KV memory
\cite{vllm-sosp2023,vattention-asplos2025,prism-osdi2026}. Desktop managers load
and unload whole models when memory is insufficient
\cite{ollama,llama-swap,vllm-sleeping,llama-cpp-model-switch}. Mobile systems
schedule DNNs on a phone's shared-memory processors or serve one LLM to all
applications
\cite{band-mobisys2022,pantheon-mobisys2024,sereno-osdi2026,llms-arxiv,elms-mobicom2025}.
In all of them, a model runs fully on the GPU or not at all. \sys keeps a
partially resident model serving by running the rest on the host, across
independently developed runtimes.

\ph{Cooperative, user-defined, and multi-resource scheduling.} Applications or
user-space agents define policies for resources
\cite{exokernel-sosp1995,schedact-tocs1992}, CPU scheduling
\cite{ghost-sosp2021,syrup-sosp2021,enoki-eurosys2024,sched-ext}, the page cache
\cite{cacheext-sosp2025}, and GPUs \cite{gpu-ext-arxiv,gavel-osdi2020}. \sys
follows cooperative designs in which an individual resource manager cooperates
with a centralized scheduler. Guests cooperate with a manager through hypercalls
\cite{xen-sosp2003}, balloon drivers \cite{esx-osdi2002}, or framework-level
rescaling \cite{antman-osdi2020}. AntMan~\cite{antman-osdi2020} and
Prism~\cite{prism-osdi2026} resize GPU memory by spilling tensors or ballooning
KV caches under a fixed execution plan, so active models stall or must stay
fully resident. \sys instead reconfigures execution strategies mid-request, so
runtimes keep progressing efficiently even with partially resident models.
Multi-resource allocation solutions divide multiple types of resources across
applications~\cite{drf-nsdi2011,tetris-sigcomm2014}, but they often cannot react
to highly bursty demands that exceed the hardware capacity of a single personal
device.

\section{Conclusion}
\label{sec:conclusion}
We presented \sys, a multi-resource scheduling system for on-device AI
applications. We observe that AI inference runtimes' offloading execution
methods can turn rigid GPU resource demands into elastic multi-resource ones.
Based on this insight, \sys provides a coordination system, allowing safe,
efficient, and fine-grained dynamic device offloading strategy reconfiguration,
and a flexible interface to express various multi-resource scheduling policies.
Evaluation results show significant improvement in application performance, a
step closer to multiprogramming on-device AI applications.

\section*{Acknowledgments}
We thank Runyu Lu, Yi Chen, and members of SymbioticLab and OrderLab at
University of Michigan for their feedback.
This work was supported in part by NSF grants CCF-2318937, CCF-2450085, and
CNS-2317751, DARPA ML2P Award HR0011-26-9-E190, and the AMD Funding Academic
Research program.

\bibliographystyle{plain}
\bibliography{references}

\clearpage
\appendix
\twocolumn[{%
\centering
\small
\captionof{table}{Evaluated workloads (FG denotes foreground and BG denotes background).}
\label{tab:eval-workloads}
\begin{tabular}{@{}lllrl@{}}
\toprule
App & Model & Runtime & GiB & Requests \\
\midrule
\multicolumn{5}{@{}l}{\textit{Workload A: A40, 63~GiB on 45~GiB usable
(1.4$\times$)}} \\
Chat (FG)  & Gemma-3-12B Q8          & llama.cpp & 15.0 & 14 turns \\
Agent (FG) & Qwen3-Coder-30B-A3B Q8  & llama.cpp & 34.0 & 6 tasks, 70 steps \\
Batch (BG) & gpt-oss-20b MXFP4       & llama.cpp & 14.0 & 5 jobs, 27 requests \\
\midrule
\multicolumn{5}{@{}l}{\textit{Workload B: A40, 66~GiB on 45~GiB usable
(1.5$\times$)}} \\
Dictation (FG) & Qwen3-ASR-1.7B Q8   & llama.cpp & 3.3 & 18 clips (11 chat, 7
agent) \\
Chat (FG)   & gpt-oss-20b MXFP4      & llama.cpp & 11.5 & 14 turns \\
Images (FG) & Z-Image-Turbo FP8      & ComfyUI            & 17.6 & 6 requests,
12 images \\
Agent (BG)  & Qwen3-Coder-30B-A3B Q8 & llama.cpp & 34.0 & 6 tasks, 70 steps \\
\midrule
\multicolumn{5}{@{}l}{\textit{Workload C: RTX 4090, 38~GiB on 22.6~GiB usable
(1.7$\times$)}} \\
Chat (FG)  & Ministral-3-14B Q8         & llama.cpp & 14.8 & as in A \\
Agent (FG) & Qwen3-Coder-30B-A3B Q3\_K\_M & llama.cpp & 17.2 & as in A \\
Batch (BG) & Gemma-4-E4B Q8             & llama.cpp & 5.7 & as in A \\
\midrule
\multicolumn{5}{@{}l}{\textit{Workload D: RTX 4090, 41~GiB on 22.6~GiB usable
(1.8$\times$)}} \\
Dictation (FG) & Qwen3-ASR-1.7B Q8 & llama.cpp & 4.2 & 40 clips (34 notes, 6
agent) \\
Chat (FG)   & Qwen2.5-7B Q8      & llama.cpp & 9.1 & 44 turns, 2 users \\
Agent (FG)  & gpt-oss-20b MXFP4  & llama.cpp & 12.8 & 9 tasks, 107 steps \\
Images (BG) & Z-Image-Turbo Q8   & sd.cpp    & 14.5 & 5 jobs, 26 images \\
\bottomrule
\end{tabular}
\vspace{1.5em}
}]

\section{Workload Details}
\label{app:workloads}

Table~\ref{tab:eval-workloads} lists the four workloads of
Section~\ref{sec:eval-setup}, ordered from highest to lowest priority. The GiB
column reports each model's fully resident GPU memory footprint, and request
counts reflect what each application completes when running alone over 300~s.
Chat replays the users' think times between turns, and batch jobs arrive roughly
once per minute. The coding agent replays the trajectories' tool pauses and
executes its tasks back to back with a review pause after each, and Workload~D's
image requests run from a single queue. Each application runs on its own CPU
cores.

\begin{figure*}[t]
  \centering
  \includegraphics[width=\textwidth]{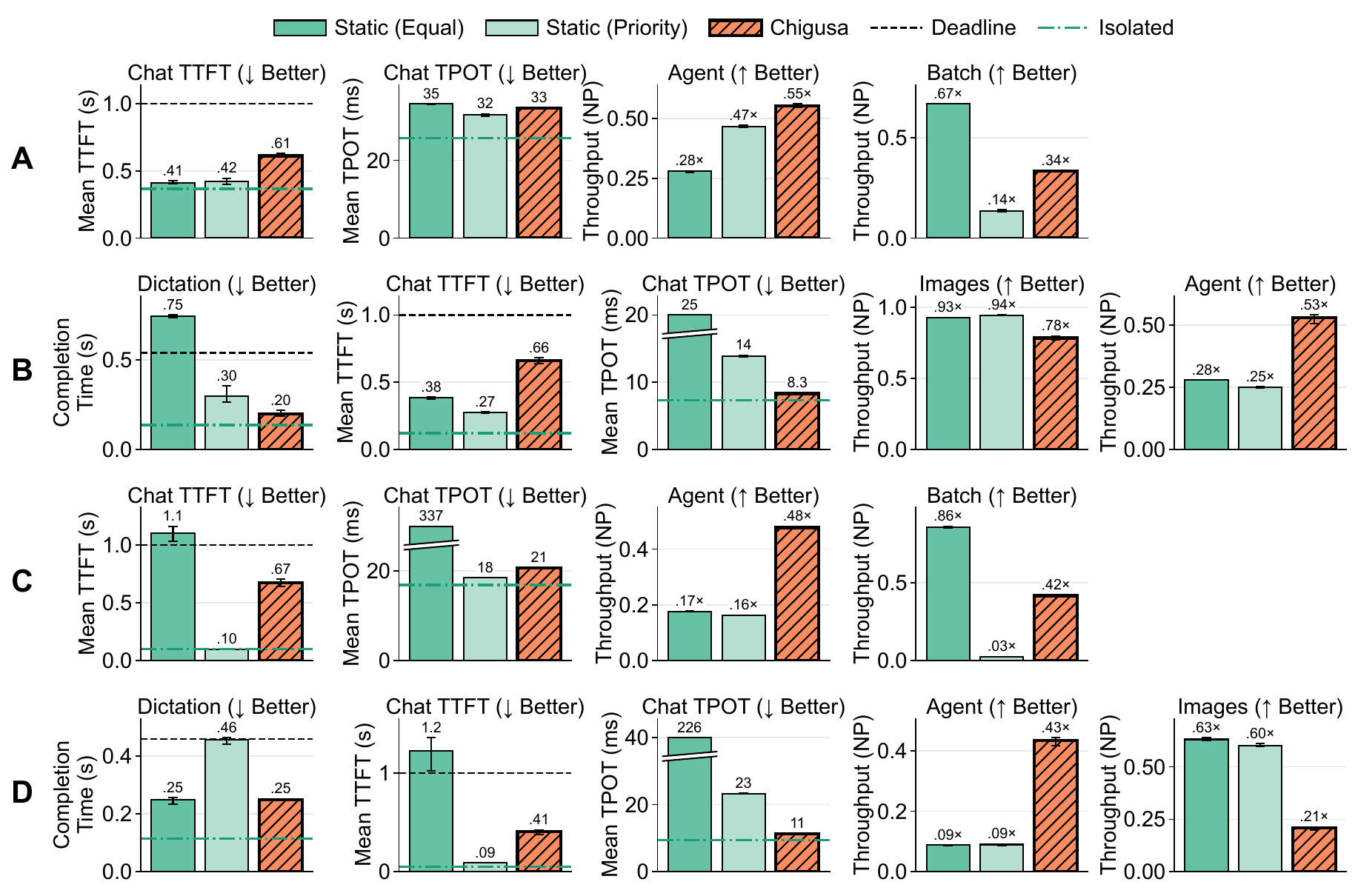}
  \caption{Static offloading on all four workloads, from the runs of
  Figure~\ref{fig:eval-e2e}. Static (Equal) gives every application an equal
  share of GPU memory, and Static (Priority) gives applications their peak
  memory in priority order (Listing~\ref{lst:policy-static}).}
  \label{fig:app-static}
\end{figure*}

\section{Throughput Calculation}
\label{app:metrics}

We report the throughput of the coding agent, batch jobs, and image generation
as \emph{normalized progress}. Eyerman and Eeckhout define a program's
normalized progress as its execution time alone divided by its execution time
when co-running with other programs~\cite{eyerman-micro2008}. Our applications
serve streams of requests rather than one program, so we measure progress as a
rate: the work an application completes per second it has a request pending,
relative to the same quantity when it runs alone:
\[
  \mathit{Throughput} = \mathit{Normalized\ Progress} = \frac{W / T}{W_{\mathrm{solo}} / T_{\mathrm{solo}}}.
\]
$T$ is the time during which the application has at least one request pending,
from the request's arrival to its completion or the end of the run, clipped to
the 300~s window. Gaps between requests, such as the coding agent's tool pauses,
are therefore excluded. $W$ is the work completed within the 300~s window,
counted in the tokens and images the application produces. Each token or image
is weighted by its time in the solo run, as described below. $W_{\mathrm{solo}}$
and $T_{\mathrm{solo}}$ are the same quantities computed from the solo run, so
an application as fast as alone scores 1. Even alone, $W_{\mathrm{solo}}$
differs slightly from $T_{\mathrm{solo}}$. A request running at the end of the
window is pending before its next token or image counts, and requests pending at
the same time, such as queued batch requests, each count their full solo work
while $T$ counts the overlap once. For the three rounds of a system, we sum $W$
and $T$ over the rounds before dividing.

\ph{Work of an LLM request.}
An LLM request's work is counted as its tokens arrive. Its first token weighs
the request's solo prefill time, which is its TTFT in the solo run,
$\mathit{TTFT}_{\mathrm{solo}}$. Each of its remaining $n-1$ tokens weighs
$(L_{\mathrm{solo}} - \mathit{TTFT}_{\mathrm{solo}})/(n-1)$, where
$L_{\mathrm{solo}}$ is the request's solo latency and $n$ its output length,
which is the same in every run because outputs are fixed to their recorded
lengths. We weigh the two phases separately because their costs differ. Prefill
processes the whole prompt in one pass, so its time grows with the prompt
length, while decode pays a roughly fixed cost per output token. Weighing every
token equally would count a long-prompt request like a short one, and counting
only finished requests would give no work to a long request cut off at the end
of the run. With these weights, a finished request's work equals its solo
latency, and a request cut off at 300~s counts the share of its solo time it
completed.

\ph{Work of an image.}
An image weighs its solo generation time and counts when it finishes within the
300~s window. An image still denoising at 300~s counts nothing, because not
every system exposes per-step progress.

\ph{Example.}
Consider a coding-agent step whose solo run has a TTFT of 0.5~s, an output of
201 tokens, and a latency of 1.9~s. Its first token weighs 0.5~s, and each later
token weighs $(1.9 - 0.5)/200 = 7$~ms. If the run ends after the step has
produced 101 tokens, the step's work is $0.5 + 100 \times 0.007 = 1.2$~s, about
63\% of its 1.9~s solo time. If it finishes, its work is the full 1.9~s. Summing
the work over all agent steps, suppose the agent completes $W = 60$~s of work
while it has a step pending for $T = 200$~s, a rate of 0.3. If the solo run
completes $W_{\mathrm{solo}} = 282$~s of work over $T_{\mathrm{solo}} = 285$~s,
a rate of 0.99, the agent's throughput is $0.3 / 0.99 \approx 0.30$.

\section{Static Offloading}
\label{app:static}

Figure~\ref{fig:app-static} compares \sys with two static policies written for
\sys. Both fix each application's GPU memory, and therefore its execution
strategy, for the whole run. Static (Equal) splits GPU memory equally, and
Static (Priority) gives each application its peak memory in priority order
(Listing~\ref{lst:policy-static}).

\begin{figure*}[t]
  \centering
  \includegraphics[width=\textwidth]{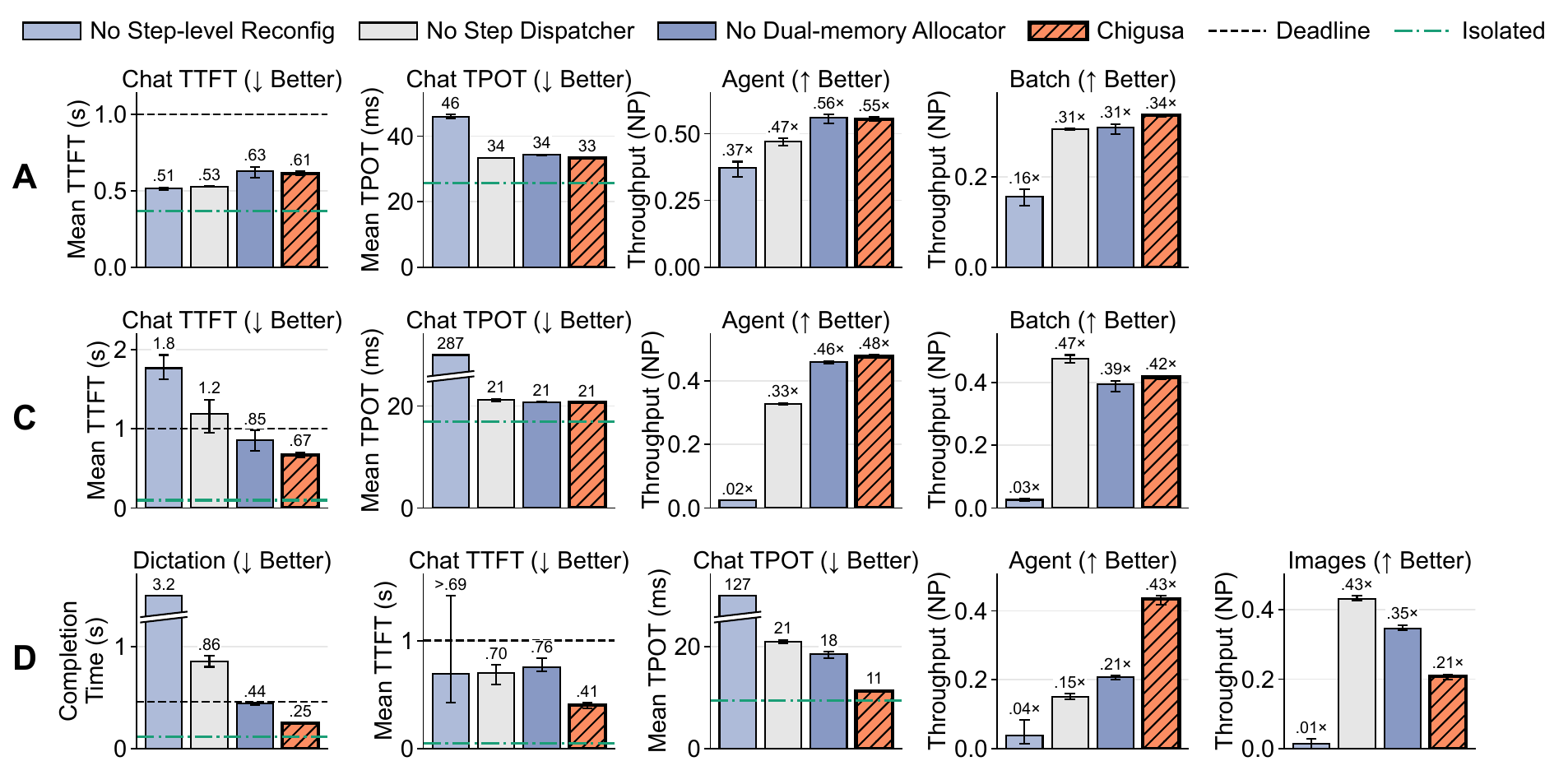}
  \caption{Ablation of \sys on Workloads A, C, and D, with the variants and
  lines of Figure~\ref{fig:eval-ablation}. Each workload starts from its \sys
  policy in Figure~\ref{fig:eval-e2e}. Without step-level reconfiguration,
  applications can wait on each other's memory in a cycle that stops every
  application. In those runs (Workload~C here and one round of Workload~B in
  Figure~\ref{fig:eval-ablation}), the core takes memory from a held application
  once no application has started a step for 5~s.}
  \label{fig:app-ablation}
\end{figure*}

A static split fixes one operating point, so it fits a workload only when the
workload's demand never changes. On a personal device, demand changes all the
time. Chat pauses between turns, the agent pauses for tools, and batch and image
jobs arrive and finish. Under a static split, memory reserved for an idle
application stays unused, while an active application keeps running offloaded.

Each bar is the mean over three rounds, and its whisker spans the lowest to the
highest round. A latency bar more than three times the highest reference line is
cut, and its label keeps the value.

Static (Priority) keeps the highest-priority applications' whole models on the
GPU, even while they are idle. Chat therefore never waits for transfers before
its first token and responds faster than under \sys, which reuses idle chat
memory for background applications and moves it back within the deadline. The
cost falls on lower-priority applications, which run mostly on the host for the
entire run, even when the applications above them are idle. On Workloads B--D,
the agent receives one-fifth to one-half of its throughput under \sys, and on
Workload~C, batch receives about 6\% of it. The static policy also sets no
latency goals (Listing~\ref{lst:policy-static}), so the step dispatcher never
holds background steps. Even dictation, whose model stays on the GPU, therefore
takes 1.5--1.8$\times$ as long as under \sys on Workloads B and D.

Static (Equal) ignores priorities. Every application receives the same share
regardless of its importance, so lower-priority applications such as batch and
images receive more throughput than under \sys, which gives them only the memory
that higher-priority applications leave unused. Meanwhile, higher-priority
applications whose models exceed their share run partly on the host for the
whole run. On Workloads C and D, chat decodes 16--20$\times$ slower than under
\sys and misses its first-token deadline on average, and on Workload~B,
dictation takes 3.8$\times$ as long. Workload~A oversubscribes the GPU the least
(1.4$\times$), so an equal share of 15~GiB holds chat's whole model. Even there,
the agent, which outranks batch, receives only half of its throughput under
\sys.

Choosing between these splits, or any split in between, requires knowing the
workload in advance, and the chosen split still holds for the whole run. \sys
follows the same priorities as Static (Priority) but moves memory as demand
shifts, so lower-priority applications use the memory that higher-priority ones
are not using at the moment.

\section{Ablation of Other Workloads}
\label{app:ablation}

Figure~\ref{fig:app-ablation} repeats the ablation of
Section~\ref{sec:eval-ablation} on Workloads A, C, and D, removing one component
at a time from each workload's \sys policy. Bars and whiskers are as in
Figure~\ref{fig:app-static}. The takeaways match Workload~B, and each component
matters most on the workload that exercises its mechanism most.

\ph{No Step-level Reconfiguration.} Without it, an application that starts a
long request offloaded stays offloaded until the request ends, even after memory
frees up. Every workload suffers, and the RTX 4090, whose GPU memory is the
scarcest, suffers most. On Workloads C and D, chat decodes more than 10$\times$
slower than under \sys and the agent nearly stops. On Workload~C, the
applications also wait on each other's memory in a cycle until the core takes
memory back.

\ph{No Step Dispatcher.} Its benefit grows with the length of background steps.
On Workload~D, long image denoising steps share the GPU with dictation and chat,
so dictation takes 3.4$\times$ as long and chat decodes about 2$\times$ slower.
Images double their throughput only by taking GPU time from higher-priority
applications. On Workload~C, background steps also delay chat's first token past
its deadline on average. Workload~A runs only LLMs with short steps, so removing
the dispatcher matters less.

\lstdefinestyle{pypolicynf}{style=cstyle, language=Python, frame=tb,
  xleftmargin=1em, numbers=left, numbersep=4pt, captionpos=b,
  emph={schedule,WAIT,HOLD,RUN}}
\begin{figure*}[t]
\begin{minipage}[t]{0.485\textwidth}
\begin{lstlisting}[style=pypolicynf, caption={Configurations of the default
  policy for Workloads A and B.}, label=lst:config-ab,
  emph={DefaultPolicy,Deadline}]
workload_a = DefaultPolicy(
  order=[chat, agent, batch],
  goals={chat: Deadline(first_token=1.0, percentile=0.9)},
  idle_timeout={agent: 1.0, batch: 4.0},
  release_when_idle=[agent],  # batch keeps its memory
  background_by="priority",   # not by equal shares
  idle_phase_budget=False,    # idle: no phase-aware budget
)
workload_b = DefaultPolicy(
  order=[dictation, chat, images, agent],
  goals={dictation: Deadline(request=0.5, percentile=0.9),
         chat: Deadline(first_token=1.0, percentile=0.5)},
  # a dictated chat turn follows its clip: start chat's
  # transfers when the clip starts, 0.15 s ahead
  follows={chat: (dictation, 0.15)},
  idle_timeout={agent: 1.0, chat: 2.0, images: 4.0,
                dictation: None},  # never idle
  release_when_idle=[images],  # agent keeps its memory
  background_by="priority",    # not by equal shares
  check_lending=False,
)
\end{lstlisting}
\end{minipage}\hfill
\begin{minipage}[t]{0.485\textwidth}
\begin{lstlisting}[style=pypolicynf, caption={Configurations of the default
  policy for Workloads C and D.}, label=lst:config-cd,
  emph={DefaultPolicy,Deadline}]
workload_c = DefaultPolicy(
  order=[chat, agent, batch],
  goals={chat: Deadline(first_token=1.0, percentile=0.5)},
  # hold an app at most 1.25 GiB short of its working
  # set instead of running it offloaded (1 GiB hysteresis)
  short_hold=(GiB(1.25), GiB(1.0)),
  check_lending=False,
)
workload_d = DefaultPolicy(
  order=[dictation, chat, agent, images],
  goals={dictation: Deadline(request=5 * dictation.solo_time,
                             percentile=0.9),
         chat: Deadline(first_token=1.0, percentile=0.5,
                        per_token=0.05)},
  standby={dictation: "min"},  # idle: keeps its minimum
  best_effort=[images],        # runs only when others idle
  background_by="priority",    # working sets by priority
  # an app paused over 0.5 s lends 1.25 GiB
  pause_lend=(GiB(1.25), 0.5),
  idle_timeout={agent: 3.0},
)
\end{lstlisting}
\end{minipage}
\end{figure*}

\ph{No Dual-memory Allocator.} The allocator helps most on Workload~D, where the
agent's throughput halves without it and chat's first token takes 1.9$\times$ as
long. On Workload~C the effect is smaller, and on Workload~A, which runs only
llama.cpp with pinned host memory, it is small.

\section{Policy Code}
\label{app:policies}

The two baseline policies below are written as \texttt{schedule} functions
(\S\ref{sec:sched-interface}), in the same pseudocode as
Listing~\ref{lst:default-policy}. The static split and model swapping reproduce
the two ends of the design space (\S\ref{sec:motiv-challenges}).
Listing~\ref{lst:policy-static} is Static (Priority) of
Appendix~\ref{app:static}. Static (Equal) instead gives every application the
same share of the GPU memory.

\lstdefinestyle{pypolicystyle}{style=cstyle, language=Python, frame=tb,
  xleftmargin=1em, numbers=left, numbersep=4pt, captionpos=b, float=h,
  emph={schedule,WAIT,HOLD,RUN}}

\begin{lstlisting}[style=pypolicystyle, caption={Static split by priority.},
  label=lst:policy-static]
def schedule(event: Event, ctx: Context) -> Plan:
  plan = Plan()
  free = ctx.gpu_capacity()
  # every app first gets the minimum it needs to run
  for a in ctx.apps():
    plan.budget[a] = a.min_memory()
    free -= plan.budget[a]
  # then up to its peak, by priority; never changes
  for a in ctx.apps_by_priority():
    extra = min(a.peak_memory() - plan.budget[a], free)
    plan.budget[a] += extra
    free -= extra
  for a in ctx.apps():
    plan.admit[a] = RUN
  return plan
\end{lstlisting}

\begin{lstlisting}[style=pypolicystyle, caption={Whole-model swapping by
  priority, as in Nixie~\cite{nixie-osdi2026}.}, label=lst:policy-swap]
def schedule(event: Event, ctx: Context) -> Plan:
  plan = Plan()
  free = ctx.gpu_capacity()
  # whole model or nothing, active apps by priority
  for a in ctx.apps_by_priority():
    if a.active and a.full_memory() <= free:
      plan.budget[a] = a.full_memory()
      free -= plan.budget[a]
    else:
      plan.budget[a] = 0
  for a in ctx.apps():
    # a higher app is active: hold; else wait until
    # its whole model is on the GPU
    if any(x.active for x in ctx.above(a)):
      plan.admit[a] = HOLD
    else:
      plan.admit[a] = WAIT
    # swap out as soon as it becomes idle
    plan.idle_timeout[a] = 0
  return plan
\end{lstlisting}

\ph{Per-workload configurations.}
Each workload runs the default policy (Listing~\ref{lst:default-policy}) with
the configurations in Listings~\ref{lst:config-ab} and~\ref{lst:config-cd}. Each
line sets one of three kinds of input. First, the priority order and goals are
what a user states, namely which applications matter most and how quickly each
must respond. A goal is a target for the scheduler, not the deadline we evaluate
in Section~\ref{sec:eval-setup}. A tighter goal keeps more memory for an
interactive application at the expense of background progress, as in
Figure~\ref{fig:eval-pareto}. Second, hints describe how the applications behave
together. For example, a dictated chat turn follows its clip (\texttt{follows}),
images run only when the other applications are idle (\texttt{best\_effort}),
and dictation keeps its minimum memory while idle (\texttt{standby}). Third, the
remaining lines are coarse thresholds, such as idle timeouts. We set them once
per workload from each application's typical behavior, such as how long it
pauses between requests. Applications exhibit recurring execution
phases~\cite{edoctor-nsdi2013}, so these settings need revisiting only when the
application set changes. Workloads A and B use earlier versions of the step-time
estimate (per application, not per step kind) and of the lending check.

\end{document}